\documentclass[
    reprint,
    superscriptaddress,
    amsmath,
    amssymb,
    aps,
    prb
]{revtex4-2}

\usepackage{graphicx}
\usepackage{bm}
\usepackage{braket}
\usepackage{mathrsfs}
\usepackage{xfrac}
\usepackage{float}
\usepackage{xcolor}

\usepackage{hyperref}
\usepackage{orcidlink}

\hypersetup{
    colorlinks=true,
    linkcolor=blue,
    citecolor=blue,
    urlcolor=blue
}

\begin{document}

\title{Orbital angular momentum and nonparaxial effects in the optical response of two-dimensional Dirac materials}

\author{\orcidlink{0009-0000-7726-9698}\ Gabriel D. Fernandes}
\affiliation{
Physics Center of Minho and Porto Universities (CF-UM-UP),
Campus of Gualtar, 4710-057 Braga, Portugal
}
\affiliation{
Aix-Marseille Univ, CNRS, CINaM, Campus de Luminy, Case 913, 13288 Marseille Cedex 09, France
}

\author{\orcidlink{0000-0002-1878-5956}\ Tatiana G. Rappoport}
\affiliation{
Physics Center of Minho and Porto Universities (CF-UM-UP),
Campus of Gualtar, 4710-057 Braga, Portugal
}
\affiliation{
International Iberian Nanotechnology Laboratory (INL),
Braga, Portugal
}
\affiliation{
Centro Brasileiro de Pesquisas Físicas,
Rio de Janeiro, Brazil
}

\author{\orcidlink{0000-0002-7928-8005}\ N. M. R. Peres}
\affiliation{
Physics Center of Minho and Porto Universities (CF-UM-UP),
Campus of Gualtar, 4710-057 Braga, Portugal
}
\affiliation{
International Iberian Nanotechnology Laboratory (INL),
Braga, Portugal
}
\affiliation{
POLIMA---Center for Polariton-driven Light--Matter Interactions,
University of Southern Denmark, Odense, Denmark
}

\date{\today}

\begin{abstract}
We develop an analytical approach for describing the optical absorption and valley-selective response of two-dimensional Dirac materials under arbitrary monochromatic propagating light beams in the low-energy regime. We demonstrate that optical absorption becomes sensitive to the spatial structure of light as the incident beam departs from the paraxial limit. As a representative example, we consider focused Laguerre–Gaussian beams and show that increasing the magnitude of their topological charge can enhance optical absorption by driving the beam progressively into the nonparaxial regime—an effect reinforced by tight focusing. As benchmarks for our theoretical results, we recover, in the paraxial regime, the universal absorption of gapless graphene ($\approx 2.3\%$) and the valley selectivity of gapped Dirac materials under circularly polarized light.
\end{abstract}

\maketitle

\section{Introduction}
\label{Section1}
Over the past few decades, advances in optics and condensed matter physics have opened new avenues for exploring and controlling light–matter interactions. 

In optics, advances in the generation and manipulation of electromagnetic fields have led to the emergence of \emph{structured light}, in which the amplitude, phase, and polarization of light are spatially engineered to achieve properties beyond those of conventional optical fields such as plane waves and Gaussian beams~\cite{T0,T1}.

A prominent example of structured light is provided by Laguerre–Gaussian beams, whose helical phase structure is associated, within the paraxial approximation, with a well-defined orbital angular momentum (OAM) of $\ell\hbar$ per photon, where $\ell$ is the topological charge~\cite{T3}. The transfer of OAM enables the generation of optical torques and the controlled rotation of microscopic particles~\cite{T4}, while the orthogonality of different OAM modes provides an additional degree of freedom for high-dimensional quantum information processing and mode-division multiplexing in classical optical communications~\cite{T5,T6}.

In parallel with these developments in optics, the isolation of graphene and the emergence of two-dimensional (2D) materials have opened new opportunities in condensed matter physics~\cite{T19,T20,T21}. Graphene, the archetypal 2D Dirac material, is particularly remarkable for its universal optical absorption. Despite being only one atom thick, suspended graphene absorbs, in the regime of universal optical conductivity, a fraction $\pi\alpha_{\mathrm{fs}}\approx 2.3\%$ of the incident light, where $\alpha_{\mathrm{fs}}$ is the fine-structure constant~\cite{T20,T21}.

The family of 2D materials has since expanded to include hexagonal boron nitride (hBN), transition-metal dichalcogenides (TMDs), black phosphorus, and magnetic van der Waals materials~\cite{T23,T24,T25,T26,T27}. In contrast to graphene, semiconducting monolayer TMDs possess a direct band gap and exhibit pronounced excitonic resonances owing to reduced dielectric screening~\cite{T28,T29,T31,T32,T33}. Moreover, the absence of inversion symmetry gives rise to valley-selective optical selection rules, whereby opposite circular polarizations selectively excite opposite valleys in momentum space~\cite{T34,T35,T36,T37}, providing the foundation for valleytronics.

Despite these distinctive optical properties, light–matter interactions in 2D materials are conventionally described assuming monochromatic plane-wave illumination or, experimentally, weakly focused Gaussian beams. This raises a fundamental question: how does the spatial structure of light influence the optical response of 2D materials? Given that the spin angular momentum (SAM) carried by circularly polarized light ($s\hbar$ per photon, where $s=\pm1$ denotes the polarization handedness) can induce a valley-selective optical response, can the additional OAM carried by Laguerre–Gaussian beams modify conventional valley-selective optical transitions or influence the total optical absorption?

Several theoretical works have taken initial steps toward addressing this question. Exploiting the $C_{3h}$ symmetry of monolayer TMDs and assuming strictly vertical optical transitions, Refs.~\cite{T38,T34,T39} derived additional optical selection rules for Laguerre–Gaussian illumination, predicting the suppression of optical absorption for specific combinations of valley index, photon helicity $s$, and topological charge $\ell$.

More recent experiments, however, have challenged this picture. Photoluminescence measurements performed on monolayer TMDs under Laguerre–Gaussian illumination reveal excitonic emission for all investigated values of the topological charge, together with a systematic blue shift of the exciton energy as $|\ell|$ increases~\cite{T41}. A possible origin of the discrepancy between theory and experiment lies in the assumption of strictly vertical optical transitions. Increasing the magnitude of the topological charge shifts the transverse-momentum distribution of the optical field toward larger momenta, enabling nonvertical optical transitions and thereby the excitation of excitons with finite center-of-mass momentum that carries higher energies~\cite{T41,T31a}. This mechanism naturally accounts for the observed blue shift and may also explain the absence of the theoretically predicted suppression of optical transitions.

Motivated by these observations, we develop a general analytical framework for describing the optical absorption and valley-selective response of 2D Dirac materials under arbitrary monochromatic propagating beams. Our formulation employs a vectorial angular-spectrum representation of light that remains valid beyond the paraxial approximation. To enable analytical calculations, we neglect transverse-momentum corrections to the electronic energies and spinor states, an approximation whose validity we argue for within the scope of propagating beams considered here. Excitonic effects are also neglected. We derive closed-form expressions demonstrating that optical absorption becomes sensitive to the spatial structure of light when transverse wavevectors are no longer negligible compared with $\omega/c$. Taking focused circularly polarized Laguerre–Gaussian beams as a representative example, we show that increasing the magnitude of the topological charge can enhance optical absorption by driving the beam progressively into the nonparaxial regime—an effect reinforced by tight focusing.

The remainder of this paper is organized as follows. In Sec.~\ref{Section2}, we introduce the angular-spectrum representation of monochromatic propagating beams, derive an exact expression for the incident optical power, and characterize the paraxial and nonparaxial regimes in terms of the transverse-wavevector distribution. In Sec.~\ref{Section3}, we formulate the light–matter interaction using the minimal-coupling prescription and derive the optical response through Fermi’s golden rule. In Sec.~\ref{Section4}, we examine the paraxial regime, recovering conventional plane-wave results and investigating the influence of structured light on valley selectivity. Finally, in Sec.~\ref{Section5}, we explore nonparaxial effects using focused circularly polarized Laguerre–Gaussian beams described within the Richards–Wolf formalism.

\section{General Monochromatic Propagating Beams}
\label{Section2}

A monochromatic electromagnetic field in vacuum can be described in terms of a vector potential

\begin{equation}
\label{potential_vector}
\mathbf{A}_{\mathrm{phys}}(\boldsymbol{\rho},z,t)
=
\Re\!\left\{
\mathbf{A}(\boldsymbol{\rho},z)e^{-i\omega t}
\right\},
\end{equation}
where $\omega$ is the angular frequency and $\boldsymbol{\rho}=(x,y)$ denotes the transverse position. Taking the $z$ axis as the optical axis, we decompose the complex amplitude into transverse and longitudinal components,

\begin{equation}
\mathbf{A}(\boldsymbol{\rho},z)
=
\mathbf{A}_{\perp}(\boldsymbol{\rho},z)
+
A_z(\boldsymbol{\rho},z)\hat{\mathbf{z}}.
\end{equation}
Throughout this work, we adopt the Coulomb gauge,

\begin{equation}
\label{coloumb_gauge}
\nabla\cdot\mathbf{A}(\boldsymbol{\rho},z)=0,
\end{equation}
and set the scalar potential to zero, as appropriate for electromagnetic beams propagating in source-free vacuum. The complex amplitudes of the electric and magnetic fields are then given by

\begin{align}
\mathbf{E}(\boldsymbol{\rho},z)
&=
i\omega\mathbf{A}(\boldsymbol{\rho},z),
\label{ccE}
\\
\mathbf{B}(\boldsymbol{\rho},z)
&=
\nabla\times\mathbf{A}(\boldsymbol{\rho},z).
\label{ccb}
\end{align}
Under these conditions, Maxwell's equations imply that
the vector potential satisfies the vector Helmholtz equation,

\begin{equation}
\nabla^2\mathbf{A}(\boldsymbol{\rho},z)=-k_0^2\mathbf{A}(\boldsymbol{\rho},z),
\end{equation}
where $k_0=\omega/c$ is the vacuum wave number and $c$ is the speed of light.

The general forward-propagating solution of the vector
Helmholtz equation subject to the Coulomb gauge condition
can be expressed using the angular-spectrum representation
(ASR)~\cite{T79}. Within this representation, the vector
potential is completely determined by its transverse
component on a reference plane $z=z_0$. The transverse
component at an arbitrary position is given by

\begin{equation}
\mathbf{A}_{\perp}(\boldsymbol{\rho},z)
=
\int
\frac{d^2\boldsymbol{q}}{(2\pi)^2}
\tilde{\mathbf{A}}_{\perp}(\boldsymbol{q},z_0)
e^{ik_z(q)(z-z_0)}
e^{i\boldsymbol{q}\cdot\boldsymbol{\rho}},
\label{A_perp}
\end{equation}
while the longitudinal component is determined by the
Coulomb gauge condition,

\begin{equation}
A_z(\boldsymbol{\rho},z)
=
-
\int
\frac{d^2\boldsymbol{q}}{(2\pi)^2}
\frac{
\boldsymbol{q}\cdot
\tilde{\mathbf{A}}_{\perp}(\boldsymbol{q},z_0)
}{
k_z(q)
}
e^{ik_z(q)(z-z_0)}
e^{i\boldsymbol{q}\cdot\boldsymbol{\rho}}.
\label{A_z}
\end{equation}
Here, $\tilde{\mathbf{A}}_{\perp}(\boldsymbol{q},z_0)$ denotes the Fourier transform of the transverse component of the vector potential on the reference plane,

\begin{equation}
\tilde{\mathbf{A}}_{\perp}(\boldsymbol{q},z_0)
=
\int
d^2\boldsymbol{\rho}\,
\mathbf{A}_{\perp}(\boldsymbol{\rho},z_0)
e^{-i\boldsymbol{q}\cdot\boldsymbol{\rho}},
\label{fourier}
\end{equation}
where $\boldsymbol{q}$ is the transverse wave vector. The corresponding longitudinal wave number is given by

\begin{equation}
k_z(q)=\sqrt{k_0^2-q^2},
\end{equation}
with $q=|\boldsymbol{q}|$. Since we consider only propagating components with positive longitudinal wave numbers, the angular spectrum is restricted to the region

\begin{equation}
q<k_0=\frac{\omega}{c},
\label{propagation_domain}
\end{equation}
thereby excluding evanescent components and modes with $k_z=0$.

The ASR describes an electromagnetic beam as a continuous
superposition of plane waves with wave vectors
$\mathbf{k}=(\boldsymbol{q},k_z(q))$, satisfying
$|\mathbf{k}|=k_0$. The transverse wave number $q$
determines the propagation angle $\theta_q$ of each
plane-wave component with respect to the optical axis
through the relations

\begin{equation}
\sin(\theta_q)=\frac{q}{k_0},
\qquad
\tan(\theta_q)=\frac{q}{k_z(q)}.
\end{equation}

As shown in the following sections, the transverse Fourier
amplitude $\tilde{\mathbf{A}}_{\perp}(\boldsymbol{q},z_0)$ 
will play a central role in the interaction of structured light
with two-dimensional materials. When the material is placed
on the reference plane $z=z_0$, this quantity directly enters
the matrix elements of the light--matter interaction Hamiltonian,
naturally accounting for nonvertical optical transitions.

To subsequently quantify optical absorption, we also need
to express the incident optical power in terms of the
angular spectrum. To this end, we start from the
time-averaged Poynting vector~\cite{T3},

\begin{equation}
\langle\mathbf{S}(\boldsymbol{\rho},z)\rangle
=
\frac{c^2\epsilon_0}{2}
\Re\!\left\{
\mathbf{E}(\boldsymbol{\rho},z)
\times
\mathbf{B}^{*}(\boldsymbol{\rho},z)
\right\}.
\label{Poyting vector}
\end{equation}
Using Eqs.~(\ref{ccE}) and~(\ref{ccb}), the longitudinal
component of the time-averaged Poynting vector can be
expressed in terms of the vector potential as

\begin{equation}
\begin{split}
\left\langle S_z(\boldsymbol{\rho},z)\right\rangle
&=
\frac{\omega c^2\epsilon_0}{2}
\Re\!\left\{
i\mathbf{A}_{\perp}(\boldsymbol{\rho},z)\cdot
\partial_z\mathbf{A}_{\perp}^{*}(\boldsymbol{\rho},z)
\right.
\\
&\qquad\qquad\left.
-
i\mathbf{A}_{\perp}(\boldsymbol{\rho},z)\cdot
\nabla_{\boldsymbol{\rho}}A_z^{*}(\boldsymbol{\rho},z)
\right\},
\end{split}
\label{Sz_vector_potential}
\end{equation}
where $\nabla_{\boldsymbol{\rho}}$ denotes the transverse
gradient. The total electromagnetic power crossing the
reference plane $z=z_0$ is obtained by integrating this
quantity over the entire transverse plane,

\begin{equation}
P_{\mathrm{total}}(z_0)
=
\int d^2\boldsymbol{\rho}\,
\left\langle S_z(\boldsymbol{\rho},z_0)\right\rangle.
\label{Ptotal_definition}
\end{equation}
Substituting the angular-spectrum expressions given by
Eqs.~(\ref{A_perp}) and~(\ref{A_z}) into
Eq.~(\ref{Sz_vector_potential}) and exploiting the
orthogonality of the plane-wave components, we obtain
the total power in the transverse wave-vector space,

\begin{align}
P_{\mathrm{total}}(z_0)
&=
\frac{\omega c^2\epsilon_0}{2}
\int
\frac{d^2\boldsymbol{q}}{(2\pi)^2}
k_z(q)
\Biggl[
\left|
\tilde{\mathbf{A}}_{\perp}(\boldsymbol{q},z_0)
\right|^2
\nonumber\\
&\qquad\qquad\qquad
+
\frac{q^2}{k_z^2(q)}
\left|
\hat{\boldsymbol{q}}\cdot
\tilde{\mathbf{A}}_{\perp}(\boldsymbol{q},z_0)
\right|^2
\Biggr],
\label{Ptotal_kspace}
\end{align}
where $\hat{\boldsymbol{q}}=\boldsymbol{q}/q$.
This expression is exact for arbitrary forward-propagating
monochromatic beams and remains valid beyond the
paraxial approximation.

The ASR also provides a natural characterization of the
paraxial regime. As demonstrated in
Appendix~\ref{Apendice1}, the paraxial approximation
corresponds to an angular spectrum concentrated in the
region

\begin{equation}
q\ll k_0=\frac{\omega}{c},
\label{paraxial_condition}
\end{equation}
such that the plane-wave components propagate at small
angles $\theta_q\ll1$ with respect to the optical axis.
Under this condition, $k_z(q)\simeq k_0$, and the
longitudinal Fourier components of the vector potential
are suppressed relative to the transverse ones by the
small factor $q/k_z(q)$, as follows from
Eq.~(\ref{A_z}).

Consequently, to leading order, the total power in
Eq.~(\ref{Ptotal_kspace}) reduces to

\begin{equation}
P_{\mathrm{paraxial}}(z_0)
=
\frac{\omega^2\epsilon_0 c}{2}
\int
\frac{d^2\boldsymbol{q}}{(2\pi)^2}
\left|
\tilde{\mathbf{A}}_{\perp}(\boldsymbol{q},z_0)
\right|^2.
\label{Pparaxial_fourier}
\end{equation}
By Parseval's theorem, this expression can equivalently
be written in real space as

\begin{equation}
P_{\mathrm{paraxial}}(z_0)
=
\frac{\omega^2\epsilon_0 c}{2}
\int
d^2\boldsymbol{\rho}\,
\left|
\mathbf{A}_{\perp}(\boldsymbol{\rho},z_0)
\right|^2,
\label{Pparaxial_realspace}
\end{equation}
recovering the familiar expression for the power carried
by paraxial optical beams~\cite{T3,T66}.

\section{Light--Matter Interaction in Two-Dimensional Dirac Materials}
\label{Section3}

\subsection{2D Dirac Hamiltonian}

Having established a general description of the incident
electromagnetic field, we now turn to the electronic
properties of the two-dimensional material, which we assume
to lie on the reference plane $z=z_0$.

In the vicinity of the inequivalent $K$ and $K'$ valleys,
the low-energy electronic properties of several 2D materials,
including graphene, hBN, and semiconducting TMDs, can be
described, neglecting spin--orbit coupling, by the effective
2D Dirac Hamiltonian~\cite{T21}

\begin{equation}
H_{0}^{\tau}(\boldsymbol{\rho})
=
-i\hbar v_{F}
\boldsymbol{\nabla}_{\boldsymbol{\rho}}
\cdot
\boldsymbol{\sigma}_{\tau}
+
\frac{\Delta}{2}\sigma_{z},
\label{eq:free-hamiltonian}
\end{equation}
where $v_F$ is the Fermi velocity, $\Delta$ is the band gap,
and $\tau=\pm1$ labels the $K$ and $K'$ valleys. The
valley-dependent Pauli vector is defined as

\begin{equation}
\boldsymbol{\sigma}_{\tau}
=
\tau\sigma_{x}\hat{\mathbf{x}}
+
\sigma_{y}\hat{\mathbf{y}},
\label{I-1}
\end{equation}
The eigenstates of $H_0^\tau$ are plane waves of the form

\begin{equation}
\psi_{\tau,\boldsymbol{k}}^{\sigma}(\boldsymbol{\rho})
=
\frac{e^{i\boldsymbol{k}\cdot\boldsymbol{\rho}}}
{\sqrt{\mathcal{A}}}
\hat{\chi}_{\tau,\boldsymbol{k}}^{\sigma},
\label{I-2}
\end{equation}
where $\mathcal{A}$ is the normalization area,
$\boldsymbol{k}=(k_x,k_y)$ is the electronic wave vector
measured relative to the center of the corresponding valley,
and $\sigma=\pm1$ labels the conduction ($+$) and valence
($-$) bands. The corresponding energy eigenvalues are

\begin{equation}
E_{\boldsymbol{k}}^{\sigma}
=
\sigma\sqrt{
\hbar^{2}v_{F}^{2}\left|\boldsymbol{k}\right|^{2}
+
\left(\frac{\Delta}{2}\right)^{2}
}.
\label{I-3}
\end{equation}
The associated two-component spinor eigenstates are given by

\begin{equation}
\hat{\chi}_{\tau,\boldsymbol{k}}^{+}
=
\begin{bmatrix}
\mathcal{C}(E_{\boldsymbol{k}}^{+})\\
\tau\mathcal{C}(E_{\boldsymbol{k}}^{-})e^{i\tau\psi_k}
\end{bmatrix}\,\,\,\,\,\,
\hat{\chi}_{\tau,\boldsymbol{k}}^{-}
=
\begin{bmatrix}
\mathcal{C}(E_{\boldsymbol{k}}^{-})\\
-\tau\mathcal{C}(E_{\boldsymbol{k}}^{+})e^{i\tau\psi_k}
\end{bmatrix},
\label{I-4}
\end{equation}
where

\begin{equation}
\mathcal{C}(E)
=
\sqrt{\frac{1}{2}\left(1+\frac{\Delta}{2E}\right)},
\label{I-5}
\end{equation}
and $\psi_k$ is the polar angle of the electronic wave vector,

\begin{equation}
\psi_k=\arctan\left(\frac{k_y}{k_x}\right).
\label{I-6}
\end{equation}

\subsection{Light--matter interaction and absorbed optical power}

The coupling between the electronic states and a monochromatic electromagnetic field is introduced through the minimal-coupling substitution,

\begin{equation}
-i\hbar\boldsymbol{\nabla}
\rightarrow
-i\hbar\boldsymbol{\nabla}
+e\mathbf{A}_{\mathrm{phys}}(\boldsymbol{\rho},z_{0}),
\label{I-7}
\end{equation}
where $\mathbf{A}_{\mathrm{phys}}(\boldsymbol{\rho},z_{0})$ is the monochromatic vector potential defined in Eq.~(\ref{potential_vector}).

Since the Dirac Hamiltonian in Eq.~(\ref{eq:free-hamiltonian}) depends only on the in-plane gradient $\nabla_{\boldsymbol{\rho}}$, only the transverse component of the vector potential contributes to the interaction. Thus, for a material lying in the plane $z=z_0$, we have

\begin{equation}
-i\hbar\boldsymbol{\nabla}_{\boldsymbol{\rho}}
\rightarrow
-i\hbar\boldsymbol{\nabla}_{\boldsymbol{\rho}}
+
e\,\Re \!\left[
\mathbf{A}_{\perp}(\boldsymbol{\rho},z_{0})
e^{-i\omega t}
\right].
\label{I-8}
\end{equation}
 
This transformation decomposes the Hamiltonian into the sum of the unperturbed Hamiltonian $H_{0}^{\tau}$ and the light--matter interaction Hamiltonian $H_{\mathrm{int}}^{\tau}$,

\begin{equation}
H_{0}^{\tau}(\boldsymbol{\rho})
\rightarrow
H^{\tau}(\boldsymbol{\rho},t)
=
H_{0}^{\tau}(\boldsymbol{\rho})
+
H_{\mathrm{int}}^{\tau}(\boldsymbol{\rho},t),
\label{I-9}
\end{equation}
where the interaction Hamiltonian is given by

\begin{equation}
H_{\mathrm{int}}^{\tau}(\boldsymbol{\rho},t)
=
V_{\tau}(\boldsymbol{\rho})e^{-i\omega t}
+
V_{\tau}^{\dagger}(\boldsymbol{\rho})e^{i\omega t},
\label{I-10}
\end{equation}
with

\begin{equation}
V_{\tau}(\boldsymbol{\rho})
=
\frac{ev_{F}}{2}\,
\mathbf{A}_{\perp}(\boldsymbol{\rho},z_{0})
\cdot
\boldsymbol{\sigma}_{\tau}.
\label{I-11}
\end{equation}

The total Hamiltonian $H^{\tau}(\boldsymbol{\rho},t)$ derived above is precisely the form required to apply Fermi's golden rule. Assuming that the Fermi energy lies within the middle of the band gap, such that the valence band is fully occupied and the conduction band is empty, the transition rate from an initial valence-band state $|-,\boldsymbol{k}\rangle$ to a final conduction-band state $|+,\boldsymbol{k}+\boldsymbol{q}\rangle$ is given by

\begin{align}
T(\boldsymbol{k},\boldsymbol{q})
&=
\frac{2\pi}{\hbar}
\left|
\langle +,\boldsymbol{k}+\boldsymbol{q}
|
V_{\tau}
|
-,\boldsymbol{k}
\rangle
\right|^{2}
\nonumber\\
&\qquad \qquad\times
\delta\!\left(
E^{+}_{\boldsymbol{k}+\boldsymbol{q}}
-
E^{-}_{\boldsymbol{k}}
-
\hbar\omega
\right),
\label{I-15_0}
\end{align}
where the transition matrix element is evaluated in position space as

\begin{align}
\langle +,\boldsymbol{k}+\boldsymbol{q}
|
V_{\tau}
|
-,\boldsymbol{k}
\rangle
&=
\nonumber\\
\int d\boldsymbol{\rho}\,
&\left[
\psi_{\tau,\boldsymbol{k}+\boldsymbol{q}}^{+}
(\boldsymbol{\rho})
\right]^{\dagger}
V_{\tau}(\boldsymbol{\rho})
\psi_{\tau,\boldsymbol{k}}^{-}
(\boldsymbol{\rho}).
\label{I-14}
\end{align}

Using the plane-wave eigenfunctions given in Eq.~(\ref{I-2}), the transition matrix element can be expressed in terms of the Fourier transform of the in-plane vector potential introduced in Eq.~(\ref{fourier}) as

\begin{align}
\langle +,\boldsymbol{k}+\boldsymbol{q}
|
V_{\tau}
|
-,\boldsymbol{k}
\rangle
&=\nonumber\\
\frac{ev_{F}}{2\mathcal{A}}
&\left[
\hat{\chi}_{\tau,\boldsymbol{k}+\boldsymbol{q}}^{+}
\right]^{\dagger}
\,
\tilde{\mathbf{A}}_{\perp}(\boldsymbol{q},z_{0})
\cdot
\boldsymbol{\sigma}_{\tau}
\,
\hat{\chi}_{\tau,\boldsymbol{k}}^{-}.
\label{I-19}
\end{align}
These transition rates provide all the ingredients required to calculate the optical absorption coefficient and investigate valley selectivity, as discussed in the next subsection.

\subsection{Total Absorption and Valley Selectivity Coefficients}

The transition rates derived in the previous subsection
allow us to determine the optical absorption associated
with each valley. We define the valley-resolved absorption
coefficient as the ratio between the optical power absorbed
in valley $\tau$, $P_{\mathrm{abs}}^{\tau}$, and the total
incident optical power $P_{\mathrm{total}}(z_0)$ derived
in Eq. (\ref{Ptotal_kspace}),

\begin{equation}
\alpha_{\tau}
=
\frac{P_{\mathrm{abs}}^{\tau}}{P_{\mathrm{total}}(z_0)}.
\end{equation}
The absorbed power is obtained by summing over all
electronic transitions, accounting for the photon energy
$\hbar\omega$ and the spin degeneracy $g_s=2$,

\begin{equation}
\begin{split}
\left\langle P_{\mathrm{abs}}^{\tau}\right\rangle
&=
g_s\hbar\omega
\sum_{\boldsymbol{k},\boldsymbol{q}}
T(\boldsymbol{k},\boldsymbol{q})
\\
&=
2\hbar\omega\mathcal{A}^{2}
\int\frac{d^{2}\boldsymbol{q}}{(2\pi)^2}
\int\frac{d^{2}\boldsymbol{k}}{(2\pi)^2}
T(\boldsymbol{k},\boldsymbol{q}),
\end{split}
\end{equation}
where, in the second line, the discrete sums have been
replaced by their continuum counterparts.

Substituting the transition rate derived in the previous
subsection, we obtain

\begin{equation}
\begin{split}
\alpha_{\tau}
&=
\frac{\pi\omega e^{2}v_F^{2}}
{P_{\mathrm{total}}(z_0)}
\int\frac{d^{2}\boldsymbol{q}}{(2\pi)^2}
\int\frac{d^{2}\boldsymbol{k}}{(2\pi)^2}
\\
&\quad\times
\left|
\left(\hat{\chi}_{\tau,\boldsymbol{k}+\boldsymbol{q}}^{+}\right)^{\dagger}
\boldsymbol{\sigma}_{\tau}\cdot
\tilde{\mathbf{A}}_{\perp}(\boldsymbol{q},z_0)
\hat{\chi}_{\tau,\boldsymbol{k}}^{-}
\right|^{2}
\\
&\quad\times
\delta\left(
E_{\boldsymbol{k}+\boldsymbol{q}}^{+}
-E_{\boldsymbol{k}}^{-}
-\hbar\omega
\right).
\end{split}
\end{equation}

To evaluate this expression analytically, we exploit
the restriction on the transverse wave vectors of
propagating beams, $q<\omega/c$, established in
Sec.~\ref{Section2}. Since $v_F\ll c$, the transverse
momentum transfer generally induces negligible changes
in the electronic energies and spinor eigenstates,
allowing us to approximate

\begin{align}
E_{\boldsymbol{k}+\boldsymbol{q}}^{\sigma}
&\approx E_{\boldsymbol{k}}^{\sigma},
\\
\hat{\chi}_{\tau,\boldsymbol{k}+\boldsymbol{q}}^{\sigma}
&\approx \hat{\chi}_{\tau,\boldsymbol{k}}^{\sigma}.
\end{align}
The validity and limitations of these approximations
are examined numerically in Appendix~\ref{Apendice2}.
The valley-resolved absorption coefficient then reduces to

\begin{equation}
\begin{split}
\alpha_{\tau}
&\approx
\frac{\pi\omega e^{2}v_F^{2}}
{P_{\mathrm{total}}(z_0)}
\int\frac{d^{2}\boldsymbol{q}}{(2\pi)^2}
\int\frac{d^{2}\boldsymbol{k}}{(2\pi)^2}
\\
&\quad\times
\left|
\left(\hat{\chi}_{\tau,\boldsymbol{k}}^{+}\right)^{\dagger}
\boldsymbol{\sigma}_{\tau}\cdot
\tilde{\mathbf{A}}_{\perp}(\boldsymbol{q},z_0)
\hat{\chi}_{\tau,\boldsymbol{k}}^{-}
\right|^{2}
\\
&\quad\times
\delta\left(
E_{\boldsymbol{k}}^{+}
-E_{\boldsymbol{k}}^{-}
-\hbar\omega
\right).
\end{split}
\end{equation}

The integral over $\boldsymbol{k}$ can now be evaluated
analytically, yielding

\begin{equation}
\begin{split}
\alpha_{\tau}
&=
\frac{\pi\alpha_{\mathrm{fs}}}{2}
\Theta(\hbar\omega-\Delta)
\\
&\quad\times
\left[
\left(1+\frac{\Delta^{2}}{\hbar^{2}\omega^{2}}\right)
Q^{(1)}
+
\frac{4\tau\Delta}{\hbar\omega}Q^{(2)}
\right],
\end{split}
\end{equation}
where $\alpha_{\mathrm{fs}}=e^{2}/(4\pi\hbar\epsilon_0c)$
is the fine-structure constant and $\Theta$ is the
Heaviside step function, which accounts for the threshold
for interband absorption. The dimensionless quantities
$Q^{(1)}$ and $Q^{(2)}$ depend exclusively on the properties
of the incident optical field and are defined as

\begin{equation}
Q^{(1)}
=
\frac{\omega^{2}\epsilon_0c}
{2P_{\mathrm{total}}(z_0)}
\int\frac{d^{2}\boldsymbol{q}}{(2\pi)^2}
\left|
\tilde{\mathbf{A}}_{\perp}(\boldsymbol{q},z_0)
\right|^{2},
\end{equation}

\begin{equation}
Q^{(2)}
=
\frac{\omega^{2}\epsilon_0c}
{2P_{\mathrm{total}}(z_0)}
\int\frac{d^{2}\boldsymbol{q}}{(2\pi)^2}
\Im\left[
\tilde{A}_{x}^{*}(\boldsymbol{q},z_0)
\tilde{A}_{y}(\boldsymbol{q},z_0)
\right].
\end{equation}

By Parseval's theorem, these quantities can equivalently
be expressed in real space as

\begin{equation}
Q^{(1)}
=
\frac{\omega^{2}\epsilon_0c}
{2P_{\mathrm{total}}(z_0)}
\int d^{2}\boldsymbol{\rho}\,
\left|\mathbf{A}_{\perp}(\boldsymbol{\rho},z_0)\right|^{2},
\end{equation}

\begin{equation}
Q^{(2)}
=
\frac{\omega^{2}\epsilon_0c}
{2P_{\mathrm{total}}(z_0)}
\int d^{2}\boldsymbol{\rho}\,
\Im\left[
A_x^{*}(\boldsymbol{\rho},z_0)
A_y(\boldsymbol{\rho},z_0)
\right].
\label{Q2}
\end{equation}

The quantities $Q^{(1)}$ and $Q^{(2)}$ play distinct
roles in the optical response of the material.
Summing the contributions from the two valleys yields
the total absorption coefficient,

\begin{equation}
\begin{split}
\alpha
&=
\alpha_{-1}+\alpha_1
\\
&=
\pi\alpha_{\mathrm{fs}}Q^{(1)}
\left(1+\frac{\Delta^{2}}{\hbar^{2}\omega^{2}}\right)
\Theta(\hbar\omega-\Delta).
\end{split}
\end{equation}

In contrast, the difference between the absorption
coefficients of the two valleys is given by

\begin{equation}
\begin{split}
\delta_\alpha
&=
\alpha_1-\alpha_{-1}
\\
&=
\pi\alpha_{\mathrm{fs}}Q^{(2)}
\frac{4\Delta}{\hbar\omega}
\Theta(\hbar\omega-\Delta).
\end{split}
\end{equation}

Thus, the influence of the incident optical field on
the total absorption is entirely determined by $Q^{(1)}$,
whereas $Q^{(2)}$ governs the absorption imbalance
between the two valleys.

The latter expression also shows that a finite band gap
is necessary for valley-selective absorption within
the present model. In particular, for graphene
($\Delta=0$), both valleys contribute equally to the
total absorption, irrespective of the properties of
the incident optical field.

\section{Paraxial Regime}
\label{Section4}

We now examine the optical response in the paraxial
regime by evaluating the quantities $Q^{(1)}$ and
$Q^{(2)}$ introduced in the previous section.

Using the expression for the power of a paraxial beam
derived in Eq.~\eqref{Pparaxial_realspace}, the quantity
$Q^{(1)}$ can be written as

\begin{equation}
Q^{(1)} =
\frac{P_{\mathrm{paraxial}}(z_0)}
{P_{\mathrm{total}}(z_0)}.
\end{equation}

For any paraxial beam, the total optical power is well
approximated by its paraxial expression. Therefore,

\begin{equation}
P_{\mathrm{total}}\approx P_{\mathrm{paraxial}}
\quad\Longrightarrow\quad
Q^{(1)}\approx 1.
\end{equation}
The total absorption coefficient in the paraxial limit
then reduces to

\begin{equation}
\alpha_0 =
\pi\alpha_{\mathrm{fs}}
\left(1+\frac{\Delta^2}{\hbar^2\omega^2}\right)
\Theta(\hbar\omega-\Delta),
\end{equation}
recovering the well-known result for 2D Dirac materials
under plane-wave illumination~\cite{T67,T68}. In particular, for
gapless graphene ($\Delta=0$), we obtain the famous $\alpha_0 = \pi\alpha_{\mathrm{fs}}\approx 2.3\%$. Importantly, our result extends the validity of this
expression beyond plane-wave illumination to arbitrary
paraxial beams, irrespective of their transverse
spatial structure.

Beyond the paraxial approximation, however,
$Q^{(1)}$ generally deviates from unity, and the total
absorption becomes sensitive to the spatial structure
of the incident field. This regime is investigated
in Sec.~\ref{Section5}.

We now turn to the valley-selective response in the
paraxial regime by examining the quantity $Q^{(2)}$.
The longitudinal component of the spin angular momentum
(SAM) density of a monochromatic electromagnetic field
is given by ~\cite{T69,T70}

\begin{equation}
\begin{split}
s_z(\boldsymbol{\rho},z)
&=
\frac{\epsilon_0}{4\omega}
\Im\left\{
\mathbf{E}^{*}(\boldsymbol{\rho},z)
\times
\mathbf{E}(\boldsymbol{\rho},z)
\right\}\cdot\hat{\mathbf{z}}
\\
&\quad+
\frac{1}{4\mu_0\omega}
\Im\left\{
\mathbf{B}^{*}(\boldsymbol{\rho},z)
\times
\mathbf{B}(\boldsymbol{\rho},z)
\right\}\cdot\hat{\mathbf{z}}.
\end{split}
\end{equation}

As shown in Appendix~\ref{Apendice3}, in the paraxial
limit this expression reduces to

\begin{equation}
s_z(\boldsymbol{\rho},z)
=
\omega\epsilon_0
\Im\left\{
A_x^{*}(\boldsymbol{\rho},z)
A_y(\boldsymbol{\rho},z)
\right\}.
\end{equation}
Substituting this result into the real-space expression
for $Q^{(2)}$, Eq. (\ref{Q2}), we obtain

\begin{equation}
Q^{(2)}
=
\frac{\omega c}{2P_{\mathrm{total}}(z_0)}
\int d^2\boldsymbol{\rho}\,
s_z(\boldsymbol{\rho},z_0).
\end{equation}

Introducing the longitudinal SAM flux and the photon
flux through the material plane,

\begin{align}
\Phi_{s_z}
&=
c\int d^2\boldsymbol{\rho}\,
s_z(\boldsymbol{\rho},z_0),
\\
\Phi_{\mathrm{photon}}
&=
\frac{P_{\mathrm{total}}(z_0)}{\hbar\omega},
\end{align}
we can rewrite $Q^{(2)}$ as

\begin{equation}
Q^{(2)}
=
\frac{1}{2\hbar}
\frac{\Phi_{s_z}}{\Phi_{\mathrm{photon}}}
=
\frac{\langle S_z\rangle_{\mathrm{photon}}}{2\hbar},
\label{missing}
\end{equation}
where $\langle S_z\rangle_{\mathrm{photon}}=\Phi_{s_z}/\Phi_{\mathrm{photon}}$ denotes
the average longitudinal SAM per photon.

Thus, in the paraxial regime, the valley-selectivity
coefficient $\delta_\alpha$ is entirely determined by
the average longitudinal SAM per photon.

Using the paraxial results $Q^{(1)}=1$ and
$Q^{(2)}=\langle S_z\rangle_{\mathrm{photon}}/(2\hbar)$,
the valley-resolved absorption coefficient becomes

\begin{equation}
\begin{split}
\alpha_\tau
&=
\frac{\pi\alpha_{\mathrm{fs}}}{2}
\Theta(\hbar\omega-\Delta)
\\
&\quad\times
\left[
1+\frac{\Delta^2}{\hbar^2\omega^2}
+
\frac{2\tau\Delta}{\hbar\omega}
\frac{\langle S_z\rangle_{\mathrm{photon}}}{\hbar}
\right].
\end{split}
\end{equation}

As an illustrative example, consider circularly
polarized paraxial light, for which
$\langle S_z\rangle_{\mathrm{photon}}=s\hbar$,
where $s=\pm1$ denotes the photon helicity.
The absorption coefficient then reduces to

\begin{equation}
\alpha_\tau
=
\frac{\pi\alpha_{\mathrm{fs}}}{2}
\left(s+\frac{\tau\Delta}{\hbar\omega}\right)^2
\Theta(\hbar\omega-\Delta).
\end{equation}
For gapped 2D Dirac materials, in the limit where
the photon energy approaches the band gap from above,
$\hbar\omega\to\Delta^+$, we obtain

\begin{equation}
\alpha_\tau
\approx
\frac{\pi\alpha_{\mathrm{fs}}}{2}(s+\tau)^2
=
2\pi\alpha_{\mathrm{fs}}\delta_{\tau,s}
\approx
4.6\%\,\delta_{\tau,s}.
\end{equation}

We thus recover the conventional valley-selection
rules discussed in the Introduction: near the band
edge, circularly polarized light selectively excites
the valley satisfying $\tau=s$, while absorption
in the opposite valley is suppressed.

These results also clarify the role of OAM in
valley-selective absorption. Since $\delta_\alpha$
is entirely determined by the average longitudinal
SAM per photon in the paraxial regime, OAM can
influence valley selectivity only insofar as it
modifies the SAM of the incident field.

For conventional paraxial beams in which SAM and OAM are decoupled, valley selectivity is therefore independent of OAM. However, these two degrees of freedom can be coupled through suitably engineered optical systems. In Appendix~\ref{Apendice4}, we illustrate how such spin–orbit coupling can be exploited to control valley selectivity via the OAM of light, thereby providing a potential route toward the development of OAM sensors.

\section{Nonparaxial Regime}
\label{Section5}

Tight focusing provides a natural way to access the
nonparaxial regime by introducing significant contributions
from plane-wave components propagating at large angles
with respect to the optical axis. In this section, we
consider tightly focused circularly polarized
Laguerre--Gaussian beams to investigate how the
topological charge $\ell$ and the focusing conditions
influence the total absorption and valley-selective
response of 2D Dirac materials.

To describe the focused electromagnetic field, we employ
the Richards--Wolf formalism, which allows us to determine
the field in the focal region from a paraxial field
defined at the entrance pupil of the focusing system
\cite{T17,T172,T76}. The 2D material is assumed to lie
at the focal plane.

\subsection{Incident Laguerre--Gaussian Beams}

We consider a circularly polarized Laguerre--Gaussian
(LG) mode with radial index $p=0$, which is a solution
of the paraxial wave equation. The beam waist plane
is assumed to coincide with the entrance pupil of
the focusing system. At this plane, the transverse
vector potential is given by

\begin{equation}
\mathbf{A}_{\mathrm{pupil}}(\boldsymbol{\rho}')
=
\frac{\hat{\mathbf{x}}+is\hat{\mathbf{y}}}{\sqrt{2}}
e^{i\ell\phi'}
LG_{0,\ell}(\rho'),
\label{LG_pupil_field}
\end{equation}
where $s=\pm1$ denotes the photon helicity and

\begin{equation}
LG_{0,\ell}(\rho')
=
\frac{A_0}{\sqrt{|\ell|!}}
\left(
\frac{\sqrt{2}\rho'}{w_0}
\right)^{|\ell|}
\exp\!\left[-\frac{\rho'^2}{w_0^2}\right].
\label{LG_radial_profile}
\end{equation}

Here, $(\rho',\phi')$ denote polar coordinates in the
entrance-pupil plane, $w_0$ is the beam waist, and $A_0$
sets the overall field amplitude. The topological
charge $\ell$ determines the OAM carried by each
photon, $\ell\hbar$, along the propagation axis.
The normalization factor $1/\sqrt{|\ell|!}$ ensures
that the total power of the incident beam is
independent of $\ell$ for fixed $A_0$ and $w_0$.

\begin{figure*}[t]
    \centering

    \begin{minipage}[c]{0.32\textwidth}
        \centering
        \includegraphics[width=\linewidth]{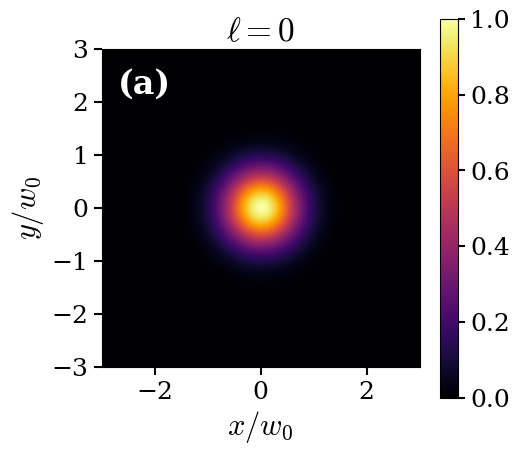}
    \end{minipage}
    \hfill
    \begin{minipage}[c]{0.32\textwidth}
        \centering
        \includegraphics[width=\linewidth]{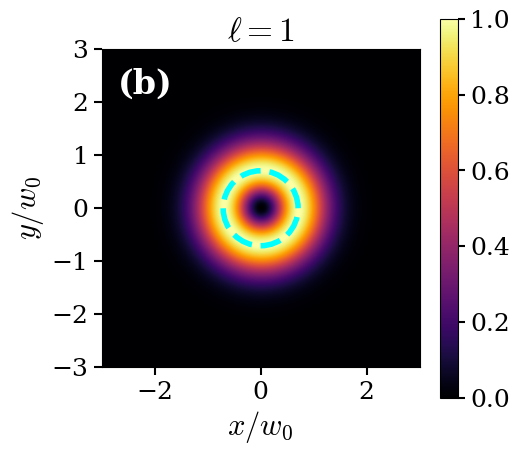}
    \end{minipage}
    \hfill
    \begin{minipage}[c]{0.32\textwidth}
        \centering
        \includegraphics[width=\linewidth]{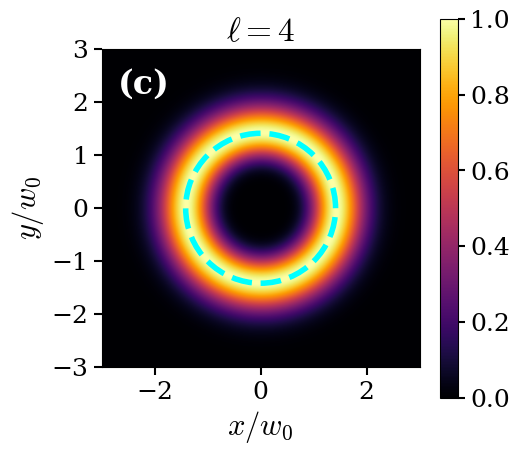}
    \end{minipage}

    \caption{
    Squared modulus of the transverse vector potential,
    $\left|\mathbf{A}_{\perp}(\boldsymbol{\rho},0)\right|^2$,
    at the beam-waist plane for (a) $\ell=0$, (b) $\ell=1$, and
    (c) $\ell=4$. For $\ell=0$, the profile is Gaussian, whereas for
    $\ell\neq0$ it develops the characteristic annular structure of a
    Laguerre--Gaussian mode. The dashed circles indicate the radial
    position of maximum intensity,
    $r_{\ell}=w_0\sqrt{|\ell|/2}$.
    }
    \label{fig:LG_real_space_distribution}
\end{figure*}

Figure~\ref{fig:LG_real_space_distribution} shows the
squared modulus of the transverse vector potential
for different values of the topological charge $\ell$.
For $\ell=0$, the profile is Gaussian, whereas for
$\ell\neq0$ it exhibits the characteristic annular
structure of an LG mode. The radius of maximum
intensity is given by

\begin{equation}
r_\ell
=
w_0\sqrt{\frac{|\ell|}{2}},
\label{LG_rmax}
\end{equation}
and is indicated by the dashed circles in the figure.
Thus, for a fixed beam waist, increasing $|\ell|$
shifts the intensity maximum toward larger radial
distances from the optical axis. As shown in the
following subsection, this radial redistribution
of the incident intensity plays a central role in
determining the angular spectrum of the focused field.

\subsection{Focused Laguerre--Gaussian Beams}
\label{subsec:RW_LG}

\begin{figure}[H]
    \centering
    \includegraphics[width=\linewidth]{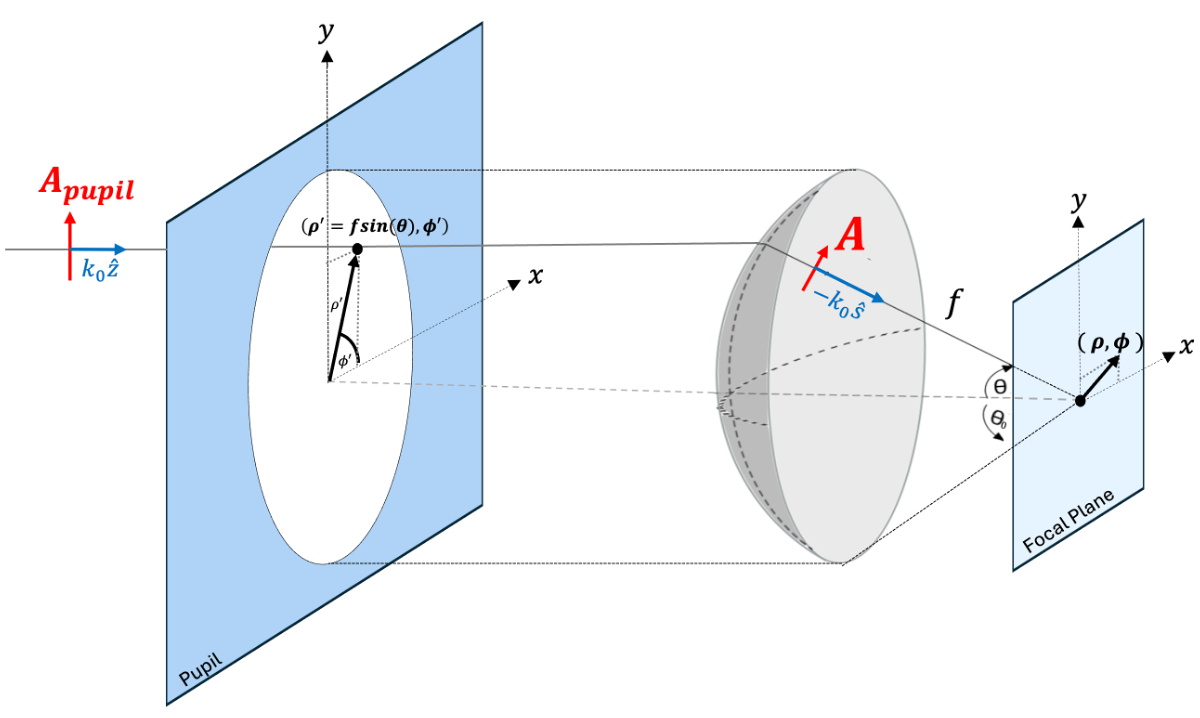}
    \caption{
    Geometry of the aplanatic focusing system employed
    in the Richards--Wolf formalism. Each point of the
    entrance pupil is mapped onto a propagation
    direction $\hat{\mathbf{s}}$ according to the
    Abbe sine condition $\rho'=f\sin\theta$.
    The redirected field components interfere in
    the focal region.
    }
    \label{Fig7-1-1}
\end{figure}

The geometry of the aplanatic focusing system
considered here is illustrated in Fig.~\ref{Fig7-1-1},
which shows the entrance pupil, the reference sphere,
and the focal plane. Within the Richards--Wolf
formalism \cite{T17,T172}, each point of the entrance pupil is mapped
onto a point on the reference sphere according to
the Abbe sine condition,

\begin{equation}
\rho'=f\sin(\theta),
\label{AbbeSine}
\end{equation}
where $f$ is the focal length of the focusing system
and $\theta$ is the polar angle on the reference
sphere. The field associated with the pupil point
$(\rho',\phi')$ is thus redirected along the unit vector

\begin{equation}
\begin{aligned}
\hat{\mathbf{s}}
={}&
\sin(\theta)\cos(\phi')\hat{\mathbf{x}}
+
\sin(\theta)\sin(\phi')\hat{\mathbf{y}}
+
\cos(\theta)\hat{\mathbf{z}},
\end{aligned}
\label{eq:s_hat_RW}
\end{equation}
with the corresponding wave vector given by
$\mathbf{k}=k_0\hat{\mathbf{s}}$, where, as in
Sec.~\ref{Section2}, $k_0=\omega/c$ is the
wave number in vacuum.




The range of propagation directions accessible to a
focusing system, such as a lens, is determined by its
numerical aperture (NA),

\begin{equation}
\mathrm{NA}=n\sin(\theta_0),
\end{equation}
where $n$ is the refractive index of the medium in
the focal region and $\theta_0$ is the maximum
convergence angle~\cite{T17,T172,T76}. The entrance-pupil
radius is chosen such that only the portion of the
incident field that can be redirected by the focusing
system is transmitted. According to the Abbe sine
condition, this radius is given by

\begin{equation}
R_{\mathrm{pupil}}=f\sin(\theta_0).
\label{Raiopupil}
\end{equation}

Introducing the polarization rotation matrix given by

\begin{widetext}
\begin{equation}
\mathbf{R}(\theta,\phi')=
\begin{pmatrix}
\cos\theta\cos^{2}\phi'+\sin^{2}\phi'
&
(\cos\theta-1)\cos\phi'\sin\phi'
&
\sin\theta\cos\phi'
\\[2mm]
(\cos\theta-1)\cos\phi'\sin\phi'
&
\cos\theta\sin^{2}\phi'+\cos^{2}\phi'
&
\sin\theta\sin\phi'
\\[2mm]
-\sin\theta\cos\phi'
&
-\sin\theta\sin\phi'
&
\cos\theta
\end{pmatrix}.
\label{RW_rotation}
\end{equation}
\end{widetext}
the vector potential resulting from the superposition of the redirected field components can be expressed through the Richards--Wolf diffraction integral~\cite{T17,T172,T76},

\begin{equation}
\begin{aligned}
\mathbf{A}(\boldsymbol{\rho},z)
={}&
-\frac{ifT_{\mathrm{obj}}}{\lambda}
\int_0^{2\pi}d\phi'
\int_0^{\theta_0}d\theta\,
\sin\theta\sqrt{\cos\theta}
\\
&\times
\exp\left[
ik_0\rho\sin\theta\cos(\phi-\phi')
+ik_0z\cos\theta
\right]
\\
&\times
\mathbf{R}(\theta,\phi')
\mathbf{A}_{\mathrm{pupil}}
(\rho'\to f\sin\theta,\phi').
\end{aligned}
\label{RW_integral}
\end{equation}
Here, $(\rho,\phi,z)$ denote cylindrical coordinates
in the focal region, with $z=0$ corresponding to the
focal plane, and $T_{\mathrm{obj}}$ is the amplitude
transmission coefficient of the focusing objective.

It should be noted that the Richards--Wolf formalism assumes that the incident LG beam is paraxial at the entrance pupil, with incident rays propagating parallel to the optical axis~\cite{T17,T172}. This is consistent with the scenario considered here, where nonparaxiality arises from the focusing process. With this in mind, the beam waist $w_0$ must be chosen sufficiently large (typically $w_0>10\lambda$) to ensure paraxial propagation. This assumption will also prove to be particularly useful very soon, as it simplifies the calculation of the optical power delivered to the focal plane, avoiding the direct evaluation of Eq.~(\ref{Ptotal_kspace}).
\par
Substituting the incident paraxial LG field given by
Eq.~(\ref{LG_pupil_field}) into Eq.~(\ref{RW_integral})
and performing the azimuthal integration over $\phi'$,
we obtain the focal-field components~\cite{T76}

\begin{align}
A_x(\boldsymbol{\rho},z)
&=
C_\ell^0e^{i\ell\phi}
\left[
I_0^{(\ell)}(\rho,z)
+
e^{i2s\phi}I_{2s}^{(\ell)}(\rho,z)
\right],
\label{RW_LG_Ax}
\\
A_y(\boldsymbol{\rho},z)
&=
isC_\ell^0e^{i\ell\phi}
\left[
I_0^{(\ell)}(\rho,z)
-
e^{i2s\phi}I_{2s}^{(\ell)}(\rho,z)
\right],
\label{RW_LG_Ay}
\\
A_z(\boldsymbol{\rho},z)
&=
-2isC_\ell^0e^{i(\ell+s)\phi}
I_s^{(\ell)}(\rho,z),
\label{RW_LG_Az}
\end{align}
where

\begin{equation}
C_\ell^0
=
\frac{(-i)^{\ell+1}\pi fT_{\mathrm{obj}}}
{\sqrt{2}\lambda\sqrt{|\ell|!}}
A_0,
\label{RW_LG_prefactor}
\end{equation}
and

\begin{align}
I_m^{(\ell)}(\rho,z)
&=
\left(\frac{\sqrt{2}f}{w_0}\right)^{|\ell|}
\int_0^{\theta_0}d\theta\,
(\sin\theta)^{|\ell|+1}
\sqrt{\cos\theta}
\notag\\
&\quad\times
\exp\!\left[
-\frac{f^2\sin^2\theta}{w_0^2}
+ik_0z\cos\theta
\right]
\notag\\
&\quad\times
f_{|m|}(\theta)
J_{\ell+m}(k_0\rho\sin\theta).
\label{RW_LG_Im}
\end{align}
Here, $J_\nu$ denotes the Bessel function of the
first kind, and the angular functions are given by

\begin{align}
f_0(\theta)&=1+\cos\theta,
\notag\\
f_1(\theta)&=\sin\theta,
\notag\\
f_2(\theta)&=1-\cos\theta.
\label{RW_angular_functions}
\end{align}

Combining the Abbe sine condition given in Eq.~(\ref{AbbeSine}) with the definition of the transverse wave number in terms of the propagation angle $\theta$, we obtain

\begin{equation}
q=k_0\sin(\theta)=k_0\frac{\rho'}{f}.
\label{RW_transverse_wavevector}
\end{equation}
This relation directly connects the radial distribution
of the incident field at the entrance pupil to the
angular spectrum of the focused field. Consequently,
the radial redistribution of intensity with increasing
$|\ell|$, illustrated in
Fig.~\ref{fig:LG_real_space_distribution}, enhances
the contribution of plane-wave components propagating
at larger angles with respect to the optical axis,
provided that they are collected by the focusing system.

\begin{figure}
    \centering
    \includegraphics[width=\linewidth]{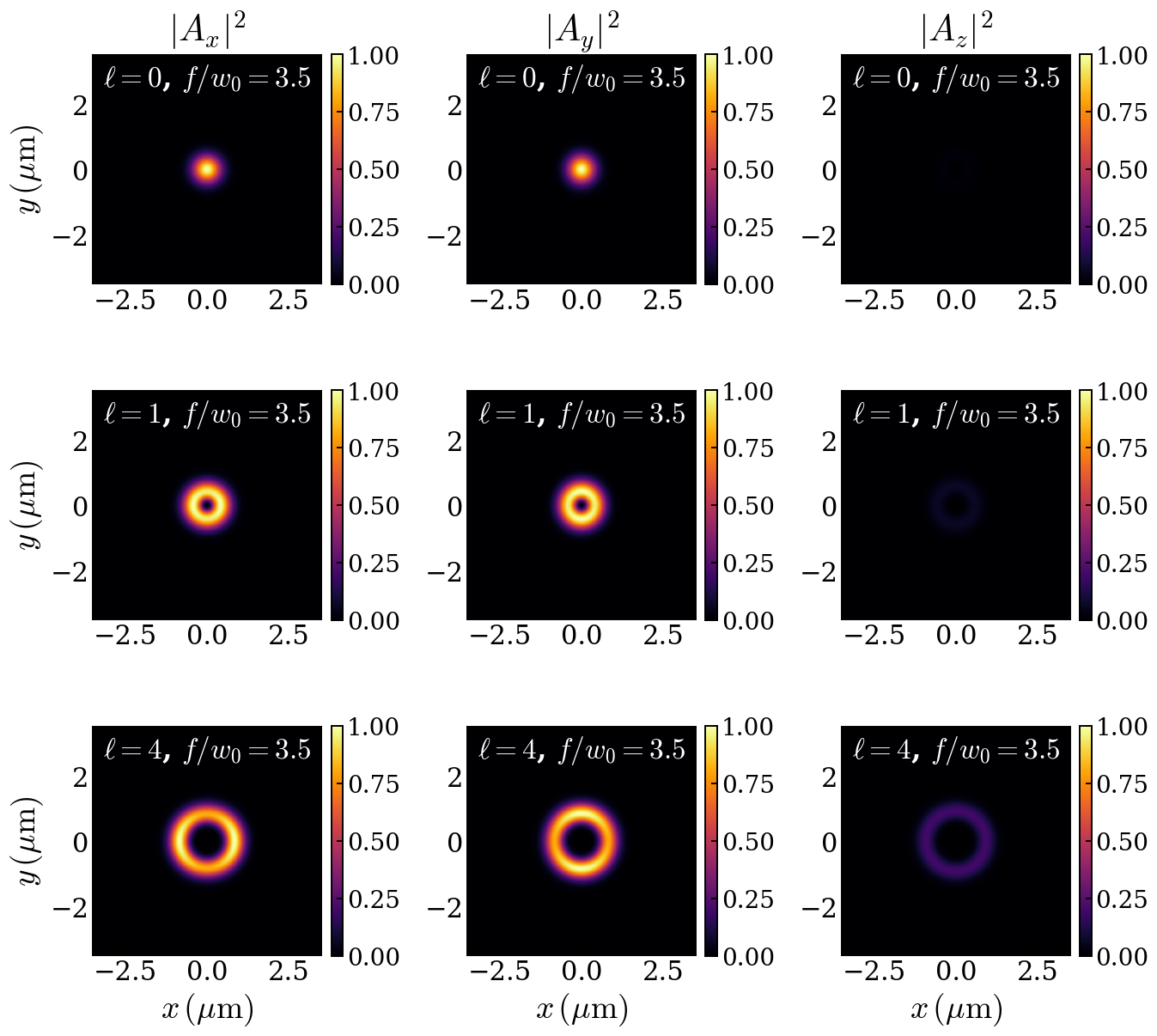}
    \caption{
    Squared moduli of the vector-potential components
    $|A_x|^2$, $|A_y|^2$, and $|A_z|^2$ at the focal
    plane for circularly polarized LG beams with
    radial index $p=0$, wavelength
    $\lambda=0.532~\mu\mathrm{m}$, and fixed
    $f/w_0=3.5$.
    }
    \label{fig:RW_ell_dependence}
\end{figure}

To illustrate the influence of $|\ell|$, we consider
a wavelength $\lambda=0.532~\mu\mathrm{m}$ and fix
the ratio $f/w_0=3.5$.
Figure~\ref{fig:RW_ell_dependence} shows the squared
moduli of the three vector-potential components at
the focal plane for different values of $\ell$. For $\ell=0$, the focused field is predominantly
transverse. As $|\ell|$ increases, the longitudinal component becomes increasingly significant relative to the transverse components, indicating a progressive departure from the paraxial regime, as discussed in the analysis of Eq.~(\ref{A_z}) in Sec.~\ref{Section2}.

The evaluation of $Q^{(1)}$ and $Q^{(2)}$ further
requires the total optical power crossing the focal
plane. For an aplanatic focusing system with a uniform
amplitude transmission coefficient $T_{\mathrm{obj}}$,
energy conservation gives

\begin{equation}
P_{\mathrm{focal}}
=
|T_{\mathrm{obj}}|^2P_{\mathrm{pupil}},
\label{eq:P_focal_RW}
\end{equation}
where $P_{\mathrm{pupil}}$ is the incident optical
power within the entrance aperture.

Since the incident beam at the entrance pupil is assumed to be paraxial within the Richards--Wolf formalism, we can use the paraxial expression for the optical power derived in Eq.~(\ref{Pparaxial_realspace}), restricting the integration to the pupil aperture. Accounting for the transmission coefficient of the objective, we obtain

\begin{equation}
P_{\mathrm{focal}}
=
\frac{|T_{\mathrm{obj}}|^2\omega^2\epsilon_0c}{2}
\int_{\rho'\leq R_{\mathrm{pupil}}}
d^2\boldsymbol{\rho}'\,
\left|
\mathbf{A}_{\mathrm{pupil}}(\boldsymbol{\rho}')
\right|^2.
\label{eq:P_focal_RW_explicit}
\end{equation}
Substituting Eq.~(\ref{LG_pupil_field}) and performing
the integration yields

\begin{equation}
\begin{aligned}
P_{\mathrm{focal}}
&=
\frac{
\pi w_0^2|T_{\mathrm{obj}}|^2
\omega^2\epsilon_0c|A_0|^2
}{
4|\ell|!
}
\\
&\quad\times
\gamma\left(
|\ell|+1,
\frac{2f^2}{w_0^2}\sin^2(\theta_0)
\right),
\end{aligned}
\label{LG_focal_power}
\end{equation}
where $\gamma(a,x)$ denotes the lower incomplete
gamma function.

To account for the finite entrance aperture, we
introduce the ratio between the radius of maximum
intensity and the entrance-pupil radius, obtained
from Eqs.~(\ref{LG_rmax}) and~(\ref{Raiopupil}),

\begin{equation}
\frac{r_\ell}{R_{\mathrm{pupil}}}
=
\frac{\sqrt{|\ell|/2}}
{(f/w_0)\sin(\theta_0)}.
\label{LG_regimes}
\end{equation}

As illustrated in Fig.~\ref{Fig7-1-1}, when the incident intensity is concentrated at radial distances much smaller than $R_{\mathrm{pupil}}$, the focused field is dominated by plane-wave components propagating at small angles and is therefore approximately paraxial. As $r_\ell$ approaches $R_{\mathrm{pupil}}$, either by increasing $|\ell|$ or by decreasing $f/w_0$, the intensity maximum is mapped onto propagation directions close to $\theta_0$. In this case, nonparaxial effects become significant for sufficiently large values of $\theta_0$, whereas the focused field remains approximately paraxial for small values of $\theta_0$. When $r_\ell\gg R_{\mathrm{pupil}}$, however, most of the incident beam lies outside the entrance aperture, resulting in a substantial reduction in the optical power delivered to the focal plane. Although this reduction may lead to a decrease in the absorbed power, the absorption coefficient remains mathematically well defined, as we will show below. The ratio $r_\ell/R_{\mathrm{pupil}}$ will therefore be used throughout the following analysis to distinguish configurations in which the intensity maximum of the incident beam lies inside or outside the entrance pupil.

With these considerations in mind, we conclude that both the degree of nonparaxiality of the focused field and the reduction in optical power due to aperture clipping are governed not only by the magnitude of the topological charge $|\ell|$ but also by $\theta_0$ and $f/w_0$.

\subsection{Total Absorption and Valley Selectivity}
\label{sec:tightly_focused_LG}

Having determined the focused electromagnetic field
and the corresponding optical power, we can now
evaluate the quantities $Q^{(1)}$ and $Q^{(2)}$
that govern the total absorption and valley-selective
response of the material. As derived in
Appendix~\ref{Apendice5}, these quantities are given by

\begin{equation}
Q_{\ell}^{(1)}
\left(\theta_0,\frac{f}{w_0}\right)
=
1+
C_{\ell}
\left(\theta_0,\frac{f}{w_0}\right),
\label{LG_Q1}
\end{equation}
and

\begin{equation}
Q_s^{(2)}
=
\frac{s}{2},
\label{LG_Q2}
\end{equation}
where the nonparaxial correction to $Q^{(1)}$ is
given by

\begin{equation}
C_\ell
\left(\theta_0,\frac{f}{w_0}\right)
=
\frac{
\displaystyle\int_0^{\theta_0}
d\theta\,W_\ell(\theta)(1-\cos\theta)^2
}{
\displaystyle 2\int_0^{\theta_0}
d\theta\,W_\ell(\theta)\cos\theta
},
\label{LG_Correction}
\end{equation}
with

\begin{equation}
W_\ell(\theta)
=
(\sin\theta)^{2|\ell|+1}
\exp\left[
-\frac{2f^2}{w_0^2}\sin^2\theta
\right].
\label{LG_angular_weight}
\end{equation}

Equation~(\ref{LG_Q2}) reveals a remarkable property
of the valley-selective response under tight focusing.
As established in Sec.~\ref{Section4}, circularly
polarized paraxial beams satisfy
$Q^{(2)}=\langle S_z\rangle_{\mathrm{photon}}/(2\hbar)=s/2$,
since $\langle S_z\rangle_{\mathrm{photon}}=s\hbar$.
For the circularly polarized paraxial LG beam incident
on the entrance pupil, Eq.~(\ref{LG_Q2}) shows that
the same value of $Q^{(2)}$ is recovered at the focal
plane, independently of the topological charge and
the focusing conditions.

Thus, despite the redistribution of the electromagnetic
field and the emergence of a longitudinal component
under tight focusing, the valley-selectivity coefficient
$\delta_\alpha$ remains unchanged for the class of
beams considered here.

In contrast, the total absorption acquires an explicit
dependence on the topological charge and the focusing
conditions through the nonparaxial correction $C_\ell$.
Substituting Eq.~(\ref{LG_Q1}) into the general
expression for the total absorption coefficient
derived in Sec.~\ref{Section3}, we obtain

\begin{equation}
\begin{aligned}
\alpha_\ell
\left(\theta_0,\frac{f}{w_0}\right)
&=
\pi\alpha_{\mathrm{fs}}
\left[
1+C_\ell
\left(\theta_0,\frac{f}{w_0}\right)
\right]
\\
&\quad\times
\left(
1+\frac{\Delta^2}{\hbar^2\omega^2}
\right)
\Theta(\hbar\omega-\Delta).
\end{aligned}
\label{LG_absorption}
\end{equation}

\begin{figure}[t]
    \centering
    \includegraphics[width=\linewidth]{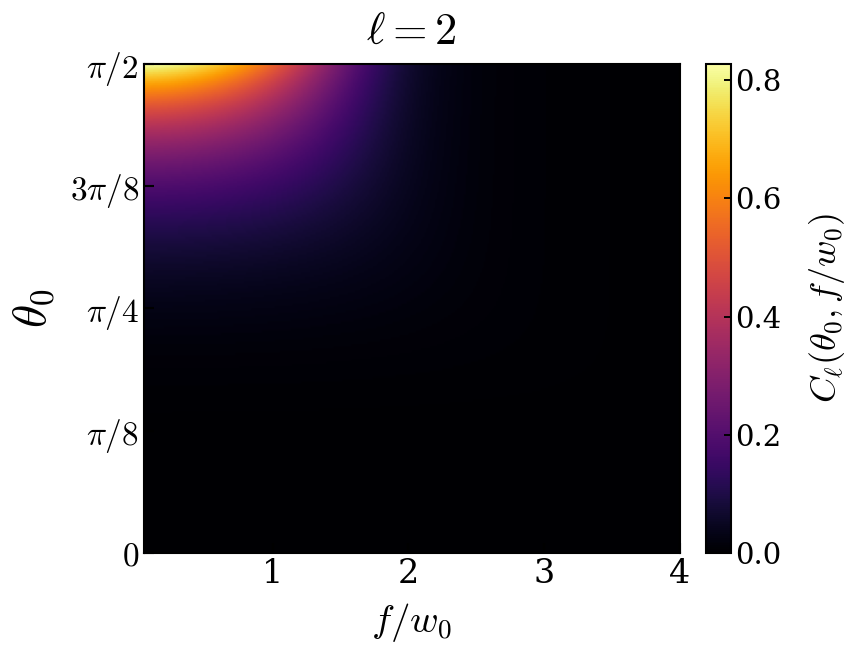}
    \caption{
    Nonparaxial correction
    $C_\ell(\theta_0,f/w_0)$ as a function of the
    maximum convergence angle $\theta_0$ and the
    ratio $f/w_0$ for a focused Laguerre--Gaussian
    beam with $\ell=2$.
    }
    \label{fig:LG_correction}
\end{figure}

Since $C_\ell\geq0$, nonparaxial effects enhance
the total absorption relative to its paraxial value.
Figure~\ref{fig:LG_correction} illustrates the
dependence of $C_\ell$ on $\theta_0$ and $f/w_0$
for a fixed topological charge $\ell=2$.
The correction vanishes in the paraxial limits
$\theta_0\to0$ or $f/w_0\to\infty$, recovering
the result derived in Sec.~\ref{Section4}.

The physical origin of this enhancement lies in the different angular dependence of the in-plane electric-field intensity, which drives electronic transitions in the two-dimensional material, and the energy flux through the material plane. For circularly polarized light, the ratio between these quantities increases with the propagation angle. The topological charge thus influences optical absorption indirectly by redistributing the angular spectrum toward larger propagation angles, rather than through a distinct absorption mechanism associated with the OAM of light.

For fixed focusing conditions, increasing $|\ell|$
enhances the nonparaxial correction, consistently
with the redistribution of the angular spectrum
toward larger transverse wave numbers discussed
in the previous subsection.

To quantify the magnitude of the absorption enhancement,
we consider gapless graphene ($\Delta=0$), for which
Eq.~(\ref{LG_absorption}) reduces to

\begin{equation}
\begin{aligned}
\alpha_\ell
\left(\theta_0,\frac{f}{w_0}\right)
&=
\pi\alpha_{\mathrm{fs}}
\left[
1+C_\ell
\left(\theta_0,\frac{f}{w_0}\right)
\right]
\\
&\approx
2.3\%
\left[
1+C_\ell
\left(\theta_0,\frac{f}{w_0}\right)
\right].
\end{aligned}
\label{LG_absorption_gap}
\end{equation}

\begin{figure}[t]
    \centering

    \begin{minipage}[t]{0.49\linewidth}
        \centering
        \includegraphics[width=\linewidth]{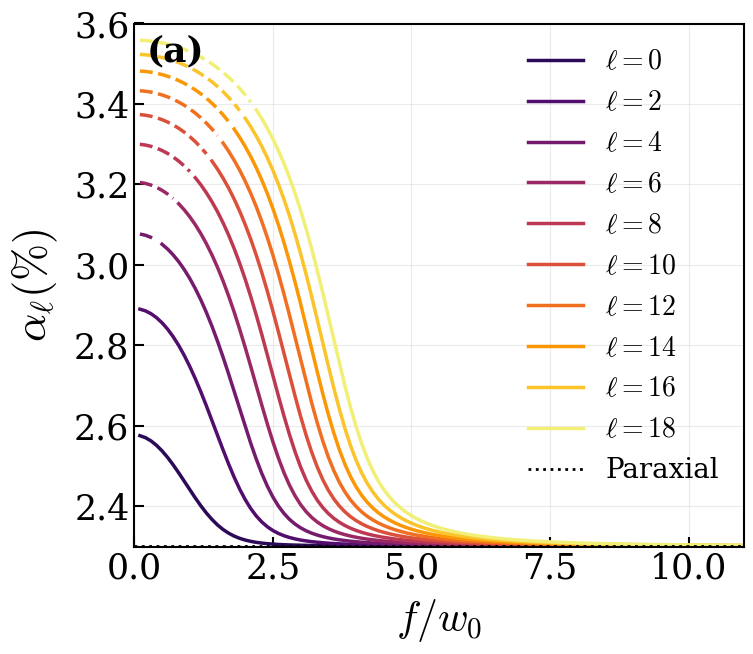}
    \end{minipage}
    \begin{minipage}[t]{0.49\linewidth}
        \centering
        \includegraphics[width=\linewidth]{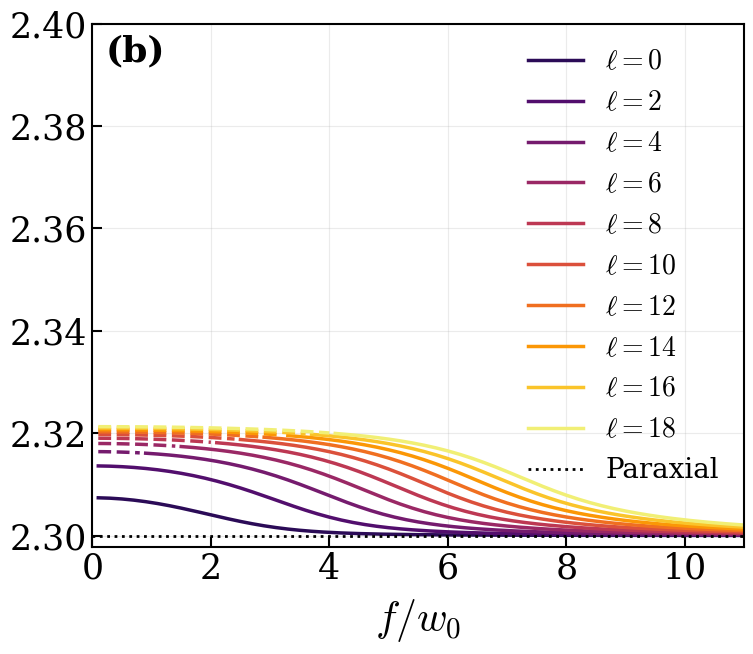}
    \end{minipage}

    \caption{
    Absorption coefficient of gapless graphene
    under focused Laguerre--Gaussian illumination
    as a function of $f/w_0$ for several values
    of the topological charge $\ell$ and
    (a) $\mathrm{NA}/n=0.95$ and
    (b) $\mathrm{NA}/n=0.50$.
    Solid and dashed portions of the curves
    correspond to $r_\ell<R_{\mathrm{pupil}}$
    and $r_\ell>R_{\mathrm{pupil}}$, respectively.
    }
    \label{fig:OAM_absorption}
\end{figure}

Figure~\ref{fig:OAM_absorption} shows the absorption
coefficient as a function of $f/w_0$ for several
values of the topological charge $\ell$ and two
experimentally accessible focusing conditions,
$\mathrm{NA}/n=0.95$ and $\mathrm{NA}/n=0.50$.
In particular, values as high as
$\mathrm{NA}/n\simeq0.95$ can be achieved using
commercially available high-numerical-aperture
objectives~\cite{NikonObjective095}.

For the high-numerical-aperture objective, the
absorption can reach approximately $1.5$ times
the universal paraxial graphene value, depending
on the choice of $|\ell|$ and $f/w_0$.
For the more moderate numerical aperture, the
enhancement is considerably smaller, reflecting
the restricted range of accessible transverse
wave numbers. In both cases, the universal
paraxial absorption is recovered as $f/w_0$
increases.

The solid and dashed portions of the curves correspond to configurations in which the intensity maximum of the incident LG beam lies inside ($r_\ell<R_{\mathrm{pupil}}$) or outside ($r_\ell>R_{\mathrm{pupil}}$) the entrance pupil, respectively. These conditions can be readily identified from Eq.~(\ref{LG_regimes}).

As discussed in the previous subsection, the optical power delivered to the focal plane can be substantially reduced in the latter regime. Although the absorption coefficient remains mathematically well defined, this reduction in optical power may hinder the experimental detection of the predicted absorption enhancement, particularly when absorption is probed indirectly through photoluminescence or photoinduced conductivity~\cite{T40,T59}. This experimental consideration motivates our distinction between the two regimes.

These results demonstrate that, for the focused
LG beams considered here, the topological charge
provides a means of controlling the total optical
absorption through the nonparaxial character of
the focused field, while the valley-selectivity
coefficient $\delta_\alpha$ remains determined
solely by the helicity of the incident beam for
fixed material parameters and photon energy.

\section{Conclusions}
\label{Section6}

In this work, we developed a general analytical
framework for describing the optical absorption and
valley-selective response of two-dimensional Dirac
materials under arbitrary monochromatic propagating
beams. By employing a vectorial angular-spectrum
representation of the electromagnetic field, our
approach incorporates the spatial structure of light
without relying on the paraxial approximation.
Within the approximations adopted here, the influence
of the incident optical field on the material response
is captured by two dimensionless quantities,
$Q^{(1)}$ and $Q^{(2)}$, which govern the total
absorption and valley selectivity, respectively.

In the paraxial regime, we demonstrated that the
conventional results for optical absorption under
plane-wave illumination extend to arbitrary paraxial
beams, independently of their transverse spatial
structure. In particular, we recovered the universal
absorption of gapless graphene,
$\alpha_0=\pi\alpha_{\mathrm{fs}}\approx2.3\%$.
Furthermore, we established that the valley-selectivity
coefficient is entirely determined by the average
longitudinal SAM per photon. Consequently, OAM can
influence valley selectivity indirectly through
optical mechanisms that couple the SAM and OAM
degrees of freedom.

Beyond the paraxial regime, the total absorption
becomes sensitive to the spatial structure of the
incident electromagnetic field. We illustrated this
behavior using focused circularly polarized
Laguerre--Gaussian beams described within the
Richards--Wolf formalism. Increasing the magnitude
of the topological charge redistributes the angular
spectrum of the focused field toward larger transverse
wave numbers, enhancing its nonparaxial character
and, consequently, the total absorption.
For gapless graphene, we showed that the absorption
coefficient can reach approximately $1.5$ times
its universal paraxial value under suitable focusing
conditions.

In contrast, the valley-selectivity coefficient
$\delta_{\alpha}$ remains unchanged under focusing
for the class of beams considered here, despite the
redistribution of the electromagnetic field and the
emergence of a longitudinal component.
Thus, the topological charge and the focusing
conditions provide a means of controlling the total
absorption without modifying the absorption imbalance
between the two valleys.
It is important to distinguish the absorption imbalance between the two valleys, \(\delta_\alpha\), from the degree of valley polarization, defined as \(\mathcal{P}_v=(\alpha_1-\alpha_{-1})/(\alpha_1+\alpha_{-1})\). Although the former remains unchanged under focusing, the latter decreases due to the enhancement of the total absorption.

Although the present analysis neglects excitonic
effects and transverse-momentum corrections to the
electronic energies and spinor states, the framework
is not restricted to Laguerre--Gaussian beams.
Its application to other classes of structured light
may reveal additional mechanisms for controlling
the optical response of two-dimensional materials.
Extending the present approach to include excitonic
effects and the finite momentum transferred to the
electronic states constitutes a natural direction
for future investigation.

Overall, our results identify the nonparaxial
character of structured light as a physical mechanism
through which its orbital angular momentum can
influence optical absorption in two-dimensional
Dirac materials.

\begin{acknowledgments}
The authors acknowledge financial support from the
Portuguese Foundation for Science and Technology (FCT)
through Project No.~2023.11755.PEX, administered by
the University of Minho.
G.D.F. and T.G.R. also acknowledge financial support
from the European Union through the Marie
Skłodowska-Curie Actions Doctoral Network (MSCA-DN),
Grant Agreement No.~101226840, during the final
stages of this work.
\end{acknowledgments}

\section{Appendices}
\appendix

\section{Paraxial Limit of the Angular–Spectrum Representation}
\label{Apendice1}
We have stated that, in the paraxial limit, a beam propagating predominantly
along the $z$-direction can be written as
\begin{equation}
    \mathbf{A}_{\perp}(\boldsymbol{\rho},z)
    =
    e^{ik_{0}(z-z_{0})}
    \mathbf{A}_{0,\perp}(\boldsymbol{\rho},z),
\end{equation}
where $\mathbf{A}_{0,\perp}(\boldsymbol{\rho},z)$ varies slowly along $z$
compared with the rapidly oscillating carrier $e^{ik_{0}(z-z_{0})}$.

In this appendix, we show that this form follows directly from the
ASR equations when the transverse momentum
distribution is concentrated in the region $q \ll k_0$.

We begin with the angular-spectrum representation of the vector
potential for a propagating beam, derived in Section~\ref{Section2},
\begin{equation}
    \mathbf{A}_{\perp}(\boldsymbol{\rho},z)
    =
    \int \frac{d^{2}\boldsymbol{q}}{(2\pi)^{2}}\,
    \tilde{\mathbf{A}}_{\perp}(\boldsymbol{q},z_{0})
    e^{ik_{z}(q)(z-z_{0})}
    e^{i\boldsymbol{q}\cdot\boldsymbol{\rho}},
\end{equation}
and
\begin{equation}
    A_{z}(\boldsymbol{\rho},z)
    =
    \int \frac{d^{2}\boldsymbol{q}}{(2\pi)^{2}}
    \left[
        -\frac{
        \boldsymbol{q}\cdot
        \tilde{\mathbf{A}}_{\perp}(\boldsymbol{q},z_{0})
        }{
        k_{z}(q)
        }
    \right]
    e^{ik_{z}(q)(z-z_{0})}
    e^{i\boldsymbol{q}\cdot\boldsymbol{\rho}},
\end{equation}
where
\begin{equation}
    k_z(q)=\sqrt{k_0^2-q^2}.
\end{equation}

If the transverse angular spectrum
$\tilde{\mathbf{A}}_{\perp}(\boldsymbol{q},z_{0})$
is concentrated in a region of characteristic width $q$ in transverse
wave-number space, with
\begin{equation}
    q \ll k_0.
\end{equation}

In this regime, the longitudinal wave number can be expanded to second
order in $q/k_0$ as
\begin{align}
    k_z(q)
    &=
    \sqrt{k_0^2-q^2}
    =
    k_0
    \left(
        1-\frac{q^2}{k_0^2}
    \right)^{1/2}
    \nonumber\\
    &\approx
    k_0-\frac{q^2}{2k_0}.
\end{align}

Substituting this paraxial approximation into the transverse component
of the angular-spectrum representation, we obtain
\begin{equation}
    \mathbf{A}_{\perp}(\boldsymbol{\rho},z)
    =
    e^{ik_0(z-z_0)}
    \mathbf{A}_{0,\perp}(\boldsymbol{\rho},z),
\end{equation}
where
\begin{equation}
    \mathbf{A}_{0,\perp}(\boldsymbol{\rho},z)
    =
    \int \frac{d^{2}\boldsymbol{q}}{(2\pi)^2}\,
    \tilde{\mathbf{A}}_{\perp}(\boldsymbol{q},z_0)
    e^{-i\frac{q^2}{2k_0}(z-z_0)}
    e^{i\boldsymbol{q}\cdot\boldsymbol{\rho}}.
\end{equation}

The longitudinal component can be analyzed in the same limit. Since the
transverse angular spectrum is concentrated in the region
$ q \ll k_0$, we have
\begin{equation}
    \frac{q}{k_z(q)}
    \approx
    \frac{q}{k_0}
    \ll 1.
\end{equation}
It follows from the angular-spectrum representation of $A_z$ that the
longitudinal component is suppressed relative to the transverse component
by a factor of order $q/k_0$. Therefore,
\begin{equation}
    |A_z| \ll |\mathbf{A}_{\perp}|,
\end{equation}
and, to leading order in the paraxial approximation, the vector potential
can be described by its transverse component alone.

It remains to show that
$\mathbf{A}_{0,\perp}(\boldsymbol{\rho},z)$
varies slowly along $z$ compared with the carrier
$e^{ik_0(z-z_0)}$.

From the expression for $\mathbf{A}_{0,\perp}(\boldsymbol{\rho},z)$,
each transverse Fourier component acquires a $z$-dependent phase of the
form
\begin{equation}
    e^{-i\gamma(q)(z-z_0)},
\end{equation}
where
\begin{equation}
    \gamma(q)
    =
    \frac{q^2}{2k_0}.
\end{equation}
Thus, $\gamma(q)$ defines the characteristic longitudinal spatial
wave number associated with each Fourier component of the envelope. The
corresponding longitudinal length scale is
\begin{equation}
    \lambda_{\gamma}(q)
    =
    \frac{2\pi}{\gamma(q)}
    =
    \frac{4\pi k_0}{q^2}.
\end{equation}
Introducing the optical wavelength
\begin{equation}
    \lambda
    =
    \frac{2\pi}{k_0},
\end{equation}
the longitudinal length scale can be written as
\begin{equation}
    \lambda_{\gamma}(q)
    =
    2
    \left(
        \frac{k_0}{q}
    \right)^2
    \lambda.
\end{equation}
Since the transverse spectrum is concentrated in the paraxial region
$ q \ll k_0$, it follows that
\begin{equation}
    \frac{\lambda_{\gamma}(q)}{\lambda}
    =
    2
    \left(
        \frac{k_0}{q}
    \right)^2
    \gg 1.
\end{equation}
Therefore, every transverse Fourier component that contributes
appreciably to the field varies along $z$ over a characteristic distance
much larger than the optical wavelength. Consequently,
$\mathbf{A}_{0,\perp}(\boldsymbol{\rho},z)$ varies slowly along the
propagation direction compared with the rapidly oscillating carrier
$e^{ik_0(z-z_0)}$.

We thus recover the standard paraxial form
\begin{equation}
        \mathbf{A}(\boldsymbol{\rho},z)
        \simeq
        e^{ik_0(z-z_0)}
        \mathbf{A}_{0,\perp}(\boldsymbol{\rho},z),
\end{equation}
where $\mathbf{A}_{0,\perp}(\boldsymbol{\rho},z)$ is a predominantly
transverse envelope whose longitudinal variation occurs on a scale much
larger than the optical wavelength.

\section{Validity of the Approximations 
\texorpdfstring{$E_{\boldsymbol{q}+\boldsymbol{\xi}}^{\sigma}\approx E_{\boldsymbol{q}}^{\sigma}$}{E(q+xi) approx E(q)}
and
\texorpdfstring{$\chi_{\boldsymbol{q}+\boldsymbol{\xi}}^{\sigma,\tau}\approx\chi_{\boldsymbol{q}}^{\sigma,\tau}$}{chi(q+xi) approx chi(q)}}
\label{Apendice2}
To assess the validity of the approximations
$E_{\boldsymbol{q}+\boldsymbol{\xi}}^{\sigma}\approx E_{\boldsymbol{q}}^{\sigma}$
and
$\chi_{\boldsymbol{q}+\boldsymbol{\xi}}^{\sigma,\tau}\approx
\chi_{\boldsymbol{q}}^{\sigma,\tau}$,
we estimate the corrections introduced by the finite photon momentum
$\boldsymbol{\xi}$. For a propagating electromagnetic field, the angular-spectrum representation imposes
$|\boldsymbol{\xi}|\leq\omega/c$. We therefore consider the largest possible momentum transfer,
$|\boldsymbol{\xi}|=\omega/c$, which provides a conservative estimate of the error associated with neglecting the photon momentum.

Writing the electronic energies and spinors in polar coordinates as
\begin{equation}
E_{\boldsymbol{q}}^{\sigma}
=
E^{\sigma}(q,\psi_q),
\qquad
\chi_{\boldsymbol{q}}^{\sigma,\tau}
=
\chi^{\sigma,\tau}(q,\psi_q),
\end{equation}
we consider the configuration in which $\boldsymbol{q}$ and $\boldsymbol{\xi}$ are parallel, such that
\begin{equation}
q\rightarrow q+\frac{\omega}{c}
=
q+\frac{\hbar\omega}{\hbar c},
\end{equation}
while the polar angle $\psi_q$ remains unchanged. We then quantify the effect of the photon momentum through the relative energy variation
\begin{equation}
\eta_E(q)
=
\frac{
\left|
E^{\sigma}\!\left(q+\frac{\omega}{c},\psi_q\right)
-
E^{\sigma}(q,\psi_q)
\right|
}{
\left|E^{\sigma}(q,\psi_q)\right|
},
\label{eta_energy}
\end{equation}
and the spinor-overlap error
\begin{equation}
\eta_{\chi}(q)
=
1-
\left|
\left[
\chi^{\sigma,\tau}
\!\left(q+\frac{\omega}{c},\psi_q\right)
\right]^{\dagger}
\chi^{\sigma,\tau}(q,\psi_q)
\right|^{2}.
\label{eta_spinor}
\end{equation}
Both quantities vanish when the photon momentum produces no appreciable modification of the electronic states.

\begin{figure}[t]
    \centering

    \begin{minipage}[t]{0.48\linewidth}
        \centering
        \includegraphics[width=\linewidth]{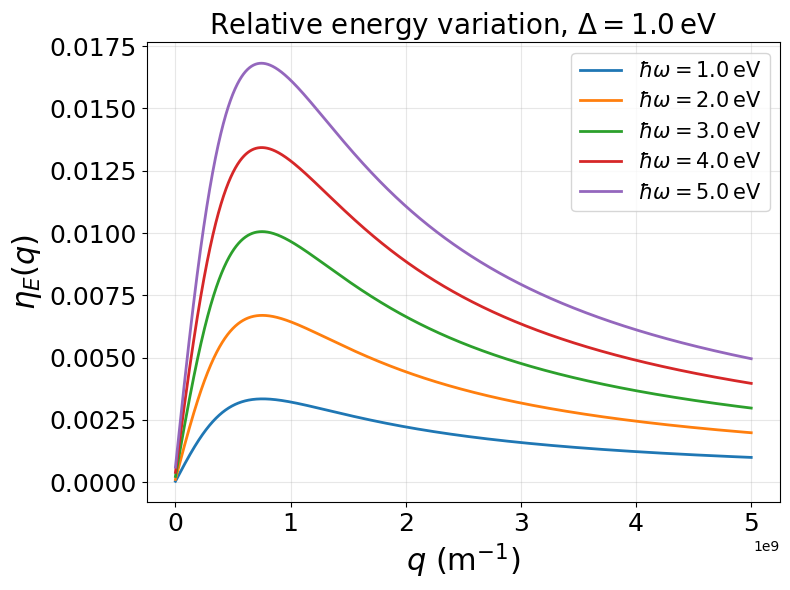}
    \end{minipage}
    \hfill
    \begin{minipage}[t]{0.48\linewidth}
        \centering
        \includegraphics[width=\linewidth]{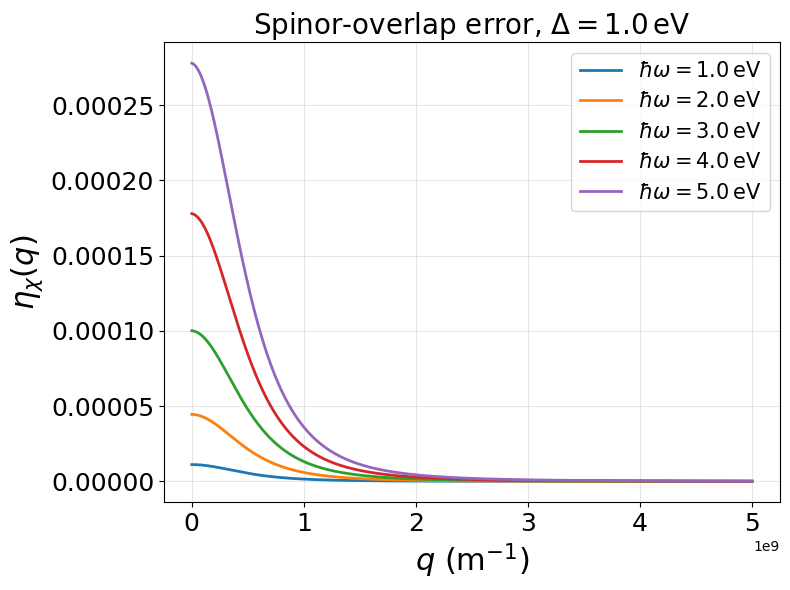}
    \end{minipage}

    \caption{
    Effect of the finite photon momentum on the electronic states for a fixed gap $\Delta=1\,\mathrm{eV}$ and different photon energies $\hbar\omega$. (a) Relative energy variation $\eta_E(q)$ and (b) spinor-overlap error $\eta_{\chi}(q)$ for the limiting case $|\boldsymbol{\xi}|=\omega/c$ with $\boldsymbol{\xi}\parallel\boldsymbol{q}$. Both corrections remain small in the range considered and decrease substantially as $\hbar\omega$ approaches the absorption threshold $\Delta$.
    }
    \label{fig:photon_momentum_error}
\end{figure}

Figure~\ref{fig:photon_momentum_error} shows these quantities for a fixed gap $\Delta=1\,\mathrm{eV}$ and photon energies ranging from $\hbar\omega=1$ to $5\,\mathrm{eV}$. Both corrections remain small throughout the momentum range considered. The relative energy correction remains below approximately $2\%$ even for the largest photon energy shown, while the spinor-overlap error is considerably smaller, remaining below $3\times10^{-4}$. Near the absorption threshold, $\hbar\omega\sim\Delta$, which is the regime of primary interest in this work, the corrections are smaller still.

As expected, both errors increase as $\hbar\omega$ increases because the maximum photon momentum $|\boldsymbol{\xi}|=\omega/c$ grows accordingly. However, photon energies much larger than the gap eventually probe electronic states increasingly far from the band edge, where the low-energy Dirac Hamiltonian itself ceases to provide an accurate description of the material. The regime in which the finite photon momentum could produce appreciably larger corrections therefore lies progressively outside the range of validity of the effective model employed in this work. These results support neglecting the photon momentum in the electronic energies and spinors within the energy and momentum range relevant to our analysis.

\section{Spin Angular Momentum Density in the Paraxial Regime}
\label{Apendice3}
For a monochromatic electromagnetic field, the physical electric and magnetic fields can be written as
\begin{equation}
\begin{aligned}
\mathbf{E}_{\mathrm{phys}}(\boldsymbol{\rho},z,t)
&=
\Re\left[
\mathbf{E}(\boldsymbol{\rho},z)e^{-i\omega t}
\right],
\\
\mathbf{B}_{\mathrm{phys}}(\boldsymbol{\rho},z,t)
&=
\Re\left[
\mathbf{B}(\boldsymbol{\rho},z)e^{-i\omega t}
\right].
\end{aligned}
\end{equation}
where $\mathbf{E}(\boldsymbol{\rho},z)$ and
$\mathbf{B}(\boldsymbol{\rho},z)$ denote the corresponding complex amplitudes.

The longitudinal component of the spin angular momentum density of a monochromatic electromagnetic field is given by~\cite{T69,T70}
\begin{align}
s_{z}
&=
\frac{\epsilon_{0}}{4\omega}
\Im\left\{
\mathbf{E}^{*}(\boldsymbol{\rho},z)
\times
\mathbf{E}(\boldsymbol{\rho},z)
\right\}
\cdot\hat{\mathbf{z}}
\notag\\
&\quad+
\frac{1}{4\mu_{0}\omega}
\Im\left\{
\mathbf{B}^{*}(\boldsymbol{\rho},z)
\times
\mathbf{B}(\boldsymbol{\rho},z)
\right\}
\cdot\hat{\mathbf{z}}.
\label{appendix_spin_density_general}
\end{align}

As shown in Sec.~\ref{Section2}, in the Coulomb gauge the complex amplitudes of the electric and magnetic fields can be expressed in terms of the vector potential as
\begin{equation}
\mathbf{E}
=
i\omega\mathbf{A},
\qquad
\mathbf{B}
=
\nabla\times\mathbf{A}.
\label{appendix_EB_vector_potential}
\end{equation}

In the paraxial regime, the vector potential may be written as
\begin{equation}
\mathbf{A}(\boldsymbol{\rho},z)
=
\mathbf{A}_{\perp}(\boldsymbol{\rho},z)
e^{ik_{z}z},
\label{appendix_paraxial_A}
\end{equation}
where
\begin{equation}
\mathbf{A}_{\perp}
=
A_{x}(\boldsymbol{\rho},z)\hat{\mathbf{x}}
+
A_{y}(\boldsymbol{\rho},z)\hat{\mathbf{y}}
\end{equation}
is transverse to the propagation direction and varies slowly along $z$, while the factor $e^{ik_{z}z}$ describes the rapidly oscillating carrier wave.

The magnetic field therefore becomes
\begin{equation}
\mathbf{B}(\boldsymbol{\rho},z)
=
\nabla\times
\left[
\mathbf{A}_{\perp}(\boldsymbol{\rho},z)
e^{ik_{z}z}
\right].
\end{equation}
Applying the product rule gives
\begin{equation}
\mathbf{B}
=
e^{ik_{z}z}
\left[
\nabla\times\mathbf{A}_{\perp}
+
ik_{z}
\hat{\mathbf{z}}
\times
\mathbf{A}_{\perp}
\right].
\label{appendix_B_exact}
\end{equation}
Since the paraxial envelope varies slowly compared with the carrier,
\begin{equation}
\left|
\nabla\times\mathbf{A}_{\perp}
\right|
\ll
k_{z}
\left|
\mathbf{A}_{\perp}
\right|,
\end{equation}
and consequently
\begin{equation}
\mathbf{B}
\simeq
ik_{z}
\hat{\mathbf{z}}
\times
\mathbf{A}_{\perp}
e^{ik_{z}z}.
\label{appendix_B_paraxial}
\end{equation}

Using
\begin{equation}
\hat{\mathbf{z}}
\times
\mathbf{A}_{\perp}
=
A_{x}\hat{\mathbf{y}}
-
A_{y}\hat{\mathbf{x}},
\end{equation}
we obtain
\begin{equation}
\mathbf{B}
\simeq
ik_{z}
\left(
-A_{y}\hat{\mathbf{x}}
+
A_{x}\hat{\mathbf{y}}
\right)
e^{ik_{z}z},
\end{equation}
so that
\begin{equation}
B_{x}
=
-ik_{z}A_{y}e^{ik_{z}z},
\qquad
B_{y}
=
ik_{z}A_{x}e^{ik_{z}z}.
\label{appendix_Bxy}
\end{equation}

The magnetic contribution to the spin density follows from
\begin{equation}
\left(
\mathbf{B}^{*}\times\mathbf{B}
\right)
\cdot\hat{\mathbf{z}}
=
B_{x}^{*}B_{y}
-
B_{y}^{*}B_{x}.
\end{equation}
Using Eq.~(\ref{appendix_Bxy}),
\begin{equation}
B_{x}^{*}B_{y}
=
-k_{z}^{2}A_{y}^{*}A_{x},
\qquad
B_{y}^{*}B_{x}
=
-k_{z}^{2}A_{x}^{*}A_{y},
\end{equation}
and hence
\begin{equation}
\left(
\mathbf{B}^{*}\times\mathbf{B}
\right)
\cdot\hat{\mathbf{z}}
=
k_{z}^{2}
\left(
A_{x}^{*}A_{y}
-
A_{y}^{*}A_{x}
\right).
\end{equation}
Since
\begin{equation}
A_{y}^{*}A_{x}
=
\left(
A_{x}^{*}A_{y}
\right)^{*},
\end{equation}
we have
\begin{equation}
A_{x}^{*}A_{y}
-
A_{y}^{*}A_{x}
=
2i\,
\Im\left\{
A_{x}^{*}A_{y}
\right\},
\end{equation}
which gives
\begin{equation}
\left(
\mathbf{B}^{*}\times\mathbf{B}
\right)
\cdot\hat{\mathbf{z}}
=
2ik_{z}^{2}
\Im\left\{
A_{x}^{*}A_{y}
\right\}.
\end{equation}
Therefore,
\begin{equation}
\frac{1}{4\mu_{0}\omega}
\Im\left\{
\left(
\mathbf{B}^{*}\times\mathbf{B}
\right)
\cdot\hat{\mathbf{z}}
\right\}
=
\frac{k_{z}^{2}}{2\mu_{0}\omega}
\Im\left\{
A_{x}^{*}A_{y}
\right\}.
\end{equation}

In the paraxial regime, $k_{z}\simeq k_{0}=\omega/c$. Using
\begin{equation}
\frac{1}{\mu_{0}c^{2}}
=
\epsilon_{0},
\end{equation}
the magnetic contribution reduces to
\begin{equation}
\frac{1}{4\mu_{0}\omega}
\Im\left\{
\mathbf{B}^{*}\times\mathbf{B}
\right\}
\cdot\hat{\mathbf{z}}
=
\frac{\omega\epsilon_{0}}{2}
\Im\left\{
A_{x}^{*}A_{y}
\right\}.
\label{appendix_spin_B}
\end{equation}

The electric contribution follows directly from
\begin{equation}
\mathbf{E}
=
i\omega
\mathbf{A}_{\perp}
e^{ik_{z}z}.
\end{equation}
One then finds
\begin{equation}
\left(
\mathbf{E}^{*}\times\mathbf{E}
\right)
\cdot\hat{\mathbf{z}}
=
2i\omega^{2}
\Im\left\{
A_{x}^{*}A_{y}
\right\},
\end{equation}
and therefore
\begin{equation}
\frac{\epsilon_{0}}{4\omega}
\Im\left\{
\mathbf{E}^{*}\times\mathbf{E}
\right\}
\cdot\hat{\mathbf{z}}
=
\frac{\omega\epsilon_{0}}{2}
\Im\left\{
A_{x}^{*}A_{y}
\right\}.
\label{appendix_spin_E}
\end{equation}

Thus, within the paraxial approximation, the electric and magnetic contributions are equal. Adding Eqs.~(\ref{appendix_spin_B}) and~(\ref{appendix_spin_E}), the longitudinal spin angular momentum density becomes
\begin{equation}
s_{z}(\boldsymbol{\rho},z)
=
\omega\epsilon_{0}
\Im\left\{
A_{x}^{*}(\boldsymbol{\rho},z)
A_{y}(\boldsymbol{\rho},z)
\right\}.
\label{appendix_spin_density_paraxial}
\end{equation}

\section{OAM-Dependent Valley Selectivity through Spin--Orbit Coupling of light}
\label{Apendice4}
In this Appendix, we illustrate an example of an optical setup that can couple the SAM and OAM of light, starting from a beam in which these two quantities are initially decoupled.

But before doing so, let us first calculate the $Q^{(2)}$ coefficient for a paraxial beam with a general Jones polarization, i.e., an elliptically polarized beam. We write the transverse vector potential as

\begin{equation}
\mathbf{A}_{\perp}(\boldsymbol{\rho},z)
=
A_{0}(\boldsymbol{\rho},z)
\hat{\boldsymbol{\epsilon}}(\theta,\delta),
\label{eq:Jones_appendix1}
\end{equation}
where
\begin{equation}
\hat{\boldsymbol{\epsilon}}(\theta,\delta)
=
\cos\theta\,\hat{\mathbf{x}}
+
e^{i\delta}\sin\theta\,\hat{\mathbf{y}},
\label{eq:Jones_appendix}
\end{equation}
is the normalized Jones polarization vector. Here, $\theta$ determines the relative amplitudes of the two transverse polarization components, while $\delta$ specifies their relative phase.

We can now use Eq.~\ref{Q2} to calculate the $Q^{(2)}$ coefficient by substituting Eq.~\ref{eq:Jones_appendix1} into it. For $P_{\mathrm{total}}$, we use the paraxial expression for the optical power derived in Eq.~\ref{Pparaxial_realspace}. This yields
\begin{equation}
Q^{(2)}
=
\frac{1}{2}
\sin\delta\,
\sin(2\theta).
\label{PVB-1}
\end{equation}

Using Eq.~\ref{missing}, we obtain the average spin angular momentum per photon as
\begin{equation}
\left\langle \mathcal{S}_z \right\rangle_{\mathrm{photon}}
=
2\hbar Q^{(2)}
=
\hbar
\sin(\delta)
\sin(2\theta).
\label{Sz_photon_paraxial}
\end{equation}

We now consider a typical paraxial incident beam carrying OAM, which can be written as
\begin{equation}
\mathbf{A}_{\mathrm{in}}(\boldsymbol{\rho},z)
=
A_{\ell}(\rho,z)
e^{i\ell\phi}
\left(
\cos\theta\,\hat{\mathbf{x}}
+
e^{i\delta}\sin\theta\,\hat{\mathbf{y}}
\right),
\label{PVB_input}
\end{equation}
where $A_{\ell}(\rho,z)$ describes the radial profile of the beam, while the azimuthal phase factor $e^{i\ell\phi}$ corresponds to an OAM of $\ell\hbar$ per photon~\cite{T3}.

For this beam, the average spin angular momentum per photon remains given by Eq.~\ref{Sz_photon_paraxial},
\begin{equation}
\left\langle \mathcal{S}_z \right\rangle_{\mathrm{photon}}
=
\hbar\sin(\delta)\sin(2\theta),
\end{equation}
and is therefore independent of the OAM index $\ell$. Hence, the SAM and OAM degrees of freedom are decoupled in the incident beam: the OAM is determined by the azimuthal phase factor $e^{i\ell\phi}$, whereas the SAM is determined solely by the polarization parameters $\theta$ and $\delta$.

\begin{figure}[t]
    \centering
    \includegraphics[width=\linewidth]{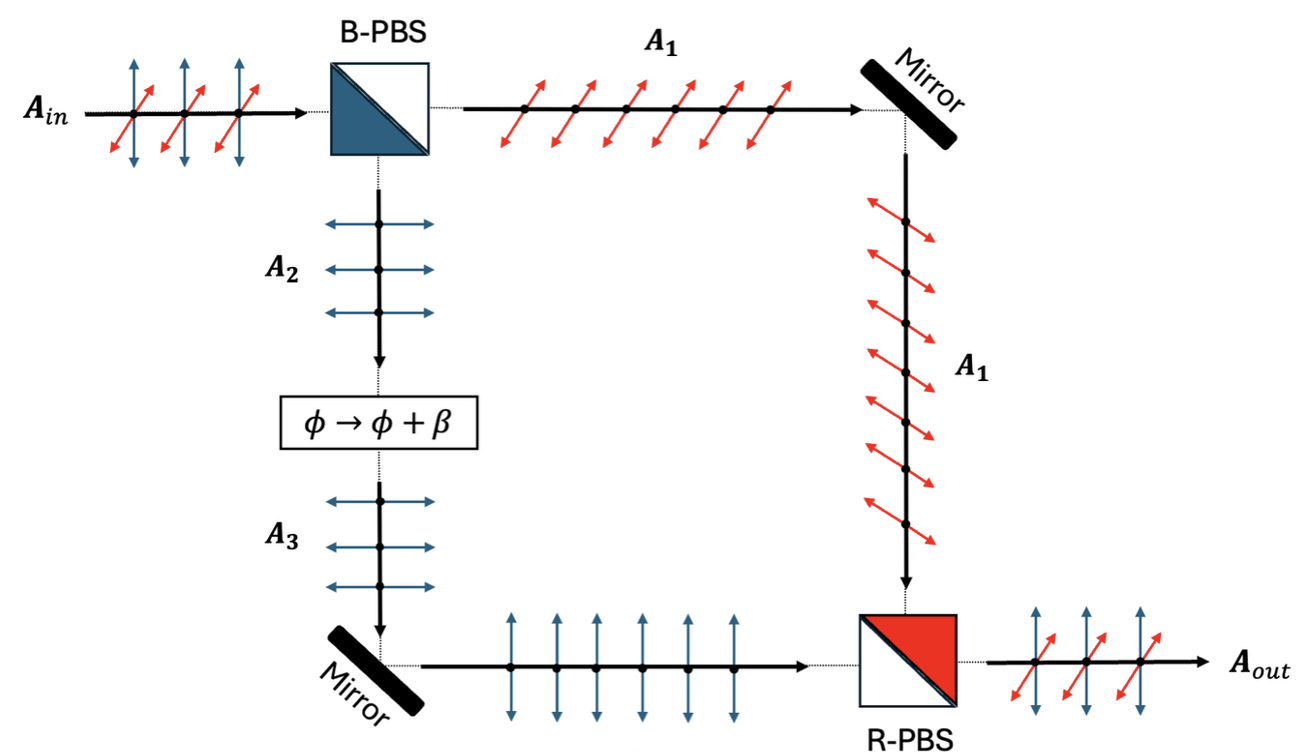}
    \caption{
    Interferometric scheme used to couple the spin angular momentum (SAM) and orbital angular momentum (OAM) degrees of freedom of a paraxial optical beam.
    The incident field $\mathbf{A}_{\mathrm{in}}$ is separated by the first polarizing beam splitter (B-PBS) into two orthogonally polarized components, $\mathbf{A}_{1}$ and $\mathbf{A}_{2}$.
    The component $\mathbf{A}_{2}$ passes through an image-rotating element that performs the transformation $\phi\rightarrow\phi+\beta$, thereby introducing the OAM-dependent phase factor $e^{i\ell\beta}$ and producing the field $\mathbf{A}_{3}$.
    After reflection by the mirrors, the two components are recombined at the second polarizing beam splitter (R-PBS), resulting in the output field $\mathbf{A}_{\mathrm{out}}$.
    The interferometer therefore converts the OAM-dependent phase into an OAM-dependent relative polarization phase, giving rise to an OAM-dependent SAM at the output.
    }
    \label{Fig9}
\end{figure}

The beam is sent through the interferometric scheme illustrated in Fig.~\ref{Fig9}. We assume that the two interferometer arms have equal optical path lengths, so that the radial envelopes undergo identical free-space propagation and remain equal at corresponding planes.

The first polarizing beam splitter separates the two orthogonally polarized components into distinct paths,
\begin{align}
\mathbf{A}_{1}(\boldsymbol{\rho},z)
&=
A_{\ell}(\rho,z)
e^{i\ell\phi}
\cos\theta\,
\hat{\mathbf{x}},
\label{PVB_A1}
\\
\mathbf{A}_{2}(\boldsymbol{\rho},z)
&=
A_{\ell}(\rho,z)
e^{i\ell\phi}
e^{i\delta}
\sin\theta\,
\hat{\mathbf{y}}.
\label{PVB_A2}
\end{align}

The second component is then sent through an image-rotating element that performs the transformation
\begin{equation}
\phi\rightarrow\phi+\beta,
\end{equation}
where $\beta$ is a fixed rotation angle. Such transformations can be implemented using, for example, Dove prisms or K-mirrors~\cite{T72,T73}. Since the field carries the azimuthal phase $e^{i\ell\phi}$, the rotation introduces an OAM-dependent phase,
\begin{equation}
e^{i\ell\phi}
\rightarrow
e^{i\ell(\phi+\beta)}
=
e^{i\ell\phi}e^{i\ell\beta}.
\end{equation}
The field in this arm therefore becomes
\begin{equation}
\mathbf{A}_{3}(\boldsymbol{\rho},z)
=
A_{\ell}(\rho,z)
e^{i\ell\phi}
e^{i(\delta+\ell\beta)}
\sin\theta\,
\hat{\mathbf{y}}.
\label{PVB_A3}
\end{equation}

After recombination at the second polarizing beam splitter, the output field is
\begin{align}
\mathbf{A}_{\mathrm{out}}(\boldsymbol{\rho},z)
&=
\mathbf{A}_{1}(\boldsymbol{\rho},z)
+
\mathbf{A}_{3}(\boldsymbol{\rho},z)
\notag\\
&=
A_{\ell}(\rho,z)
e^{i\ell\phi}
\left[
\cos\theta\,\hat{\mathbf{x}}
+
e^{i(\delta+\ell\beta)}
\sin\theta\,\hat{\mathbf{y}}
\right],
\label{PVB_output}
\end{align}
or, equivalently,
\begin{equation}
\mathbf{A}_{\mathrm{out}}(\boldsymbol{\rho},z)
=
A_{\ell}(\rho,z)
e^{i\ell\phi}
\hat{\boldsymbol{\epsilon}}
\left(
\theta,\delta+\ell\beta
\right).
\label{PVB_output_compact}
\end{equation}

The azimuthal factor $e^{i\ell\phi}$ is preserved, so the OAM of the beam remains unchanged. The polarization state, however, now depends explicitly on $\ell$ through the relative phase $\delta+\ell\beta$. Applying Eq.~(\ref{PVB-1}) to the output field gives
\begin{equation}
Q^{(2)}(\ell)
=
\frac{1}{2}
\sin(\delta+\beta\ell)
\sin(2\theta).
\label{PVB_Q2}
\end{equation}

Using Eq.~\ref{missing}, the average spin angular momentum per photon at the output becomes
\begin{equation}
\left\langle \mathcal{S}_z \right\rangle_{\mathrm{photon}}^{\mathrm{out}}
=
2\hbar Q^{(2)}(\ell)
=
\hbar
\sin(\delta+\beta\ell)
\sin(2\theta).
\label{PVB_Sz_output}
\end{equation}

In contrast to the incident beam, the average spin angular momentum per photon at the output now depends explicitly on the OAM index $\ell$. Therefore, the polarization state, and consequently the SAM of the output beam, depends on its OAM. In this sense, the interferometric scheme couples the SAM and OAM degrees of freedom, even though the azimuthal phase factor $e^{i\ell\phi}$, and hence the OAM value itself, remains unchanged.

Accordingly, the valley-selectivity parameter becomes
\begin{equation}
\delta_{\alpha}^{\mathrm{out}}(\ell)
=
2\pi\alpha_{\mathrm{fs}}
\frac{\Delta}{\hbar\omega}
\sin(\delta+\beta\ell)
\sin(2\theta)
\Theta(\hbar\omega-\Delta).
\label{PVB_delta_output}
\end{equation}

Equation~\ref{PVB_delta_output} shows that the valley selectivity varies periodically with the OAM index $\ell$. In particular, as $\ell$ is varied, the valley-selective response can be continuously modulated and can even change sign. This behavior follows directly from the OAM dependence of the spin angular momentum in Eq.~\ref{PVB_Sz_output}. Thus, the interferometer converts an OAM-dependent phase into an OAM-dependent spin angular momentum, which in turn controls the valley-selective optical response.

This coupling also suggests a possible experimental method for probing the OAM index. Conventional measurements of large topological charges commonly rely on interference patterns whose number of azimuthal features increases with $|\ell|$. For sufficiently large values of $|\ell|$, the decreasing separation between these features eventually becomes limited by the spatial resolution of the imaging system, making the direct determination of $\ell$ increasingly challenging~\cite{T74}.

Within the present scheme, the OAM index could instead be inferred indirectly through an electronic observable. In particular, the OAM-dependent quantity $Q^{(2)}(\ell)$ gives rise to an $\ell$-dependent valley imbalance $\delta_{\alpha}^{\mathrm{out}}(\ell)$. As discussed previously, in the presence of a static electric field, a finite valley imbalance produces a photoinduced Hall response~\cite{T59}. Consequently, the resulting Hall signal acquires an indirect dependence on the OAM index $\ell$ through $Q^{(2)}(\ell)$.

The setup shown in Fig.~\ref{Fig9} therefore provides a proof of concept for converting the orbital angular momentum of a paraxial optical beam into a measurable valley-dependent electronic response. Importantly, this effect does not originate from a direct coupling of the material to the OAM of the incident light. Rather, the interferometric system converts the OAM dependence into an OAM-dependent spin angular momentum, which subsequently controls the valley-selective electronic response.

\section{Derivation of 
\texorpdfstring{$Q^{(1)}$}{Q(1)} and 
\texorpdfstring{$Q^{(2)}$}{Q(2)} 
for Tightly Focused Laguerre--Gaussian Beams}
\label{Apendice5}
In this Appendix, we derive the factors $Q^{(1)}$ and $Q^{(2)}$ for the tightly focused $p=0$ Laguerre--Gaussian beams considered in subsection.~\ref{subsec:RW_LG}. We start from the focused-field components
\begin{align}
A_{x}(\boldsymbol{\rho},z)
&=
C_{\ell}^{0}
e^{i\ell\phi}
\left[
I_{0}^{(\ell)}(\rho,z)
+
e^{i2s\phi}
I_{2s}^{(\ell)}(\rho,z)
\right],
\\
A_{y}(\boldsymbol{\rho},z)
&=
isC_{\ell}^{0}
e^{i\ell\phi}
\left[
I_{0}^{(\ell)}(\rho,z)
-
e^{i2s\phi}
I_{2s}^{(\ell)}(\rho,z)
\right],
\\
A_{z}(\boldsymbol{\rho},z)
&=
-2isC_{\ell}^{0}
e^{i(\ell+s)\phi}
I_{s}^{(\ell)}(\rho,z),
\end{align}
where
\begin{equation}
C_{\ell}^{0}
=
\frac{
(-i)^{\ell+1}\pi fT_{\mathrm{obj}}
}{
\sqrt{2}\lambda\sqrt{|\ell|!}
}
A_{0},
\end{equation}
and
\begin{align}
I_{m}^{(\ell)}(\rho,z)
&=
\left(
\frac{\sqrt{2}f}{w_{0}}
\right)^{|\ell|}
\int_{0}^{\theta_{0}}
d\theta\,
(\sin\theta)^{|\ell|+1}
\sqrt{\cos\theta}
\notag\\
&\quad\times
\exp\left[
-\frac{f^{2}\sin^{2}\theta}{w_{0}^{2}}
+
ik_{0}z\cos\theta
\right]
\notag\\
&\quad\times
f_{|m|}(\theta)
J_{\ell+m}
\left(
k_{0}\rho\sin\theta
\right).
\label{appendix_Im}
\end{align}
The quantities of interest are defined as
\begin{equation}
Q^{(1)}
=
\frac{
\omega^{2}\epsilon_{0}c
}{
2P_{\mathrm{focal}}
}
\int
d^{2}\boldsymbol{\rho}\,
\left|
\mathbf{A}_{\perp}(\boldsymbol{\rho},0)
\right|^{2},
\label{appendix_Q1_def}
\end{equation}
and
\begin{equation}
Q^{(2)}
=
\frac{
\omega^{2}\epsilon_{0}c
}{
2P_{\mathrm{focal}}
}
\int
d^{2}\boldsymbol{\rho}\,
\Im
\left\{
A_{x}^{*}(\boldsymbol{\rho},0)
A_{y}(\boldsymbol{\rho},0)
\right\},
\label{appendix_Q2_def}
\end{equation}
where the total power delivered to the focal region is
\begin{equation}
P_{\mathrm{focal}}
=
\frac{
\pi w_{0}^{2}T_{\mathrm{obj}}^{2}
\omega^{2}\epsilon_{0}c
|A_{0}|^{2}
}{
4|\ell|!
}
\gamma
\left(
|\ell|+1,
\frac{2f^{2}}{w_{0}^{2}}
\sin^{2}\theta_{0}
\right).
\label{appendix_Pfocal}
\end{equation}

Using the expressions for $A_x$ and $A_y$, the integration over the azimuthal coordinate can be performed analytically. The oscillatory cross terms vanish upon integration over $\phi$, giving
\begin{align}
\int d^{2}\boldsymbol{\rho}\,
\left|\mathbf{A}_{\perp}\right|^{2}
&=
4\pi |C_{\ell}^{0}|^{2}
\int_{0}^{\infty}
\rho\,d\rho
\notag\\
&\quad\times
\left[
\left(I_{0}^{(\ell)}\right)^{2}
+
\left(I_{2s}^{(\ell)}\right)^{2}
\right],
\label{appendix_transverse_integral}
\end{align}
and
\begin{align}
\int d^{2}\boldsymbol{\rho}\,
\Im\left\{A_{x}^{*}A_{y}\right\}
&=
2\pi s |C_{\ell}^{0}|^{2}
\int_{0}^{\infty}
\rho\,d\rho
\notag\\
&\quad\times
\left[
\left(I_{0}^{(\ell)}\right)^{2}
-
\left(I_{2s}^{(\ell)}\right)^{2}
\right].
\label{appendix_spin_integral}
\end{align}
Since
\begin{equation}
|C_{\ell}^{0}|^{2}
=
\frac{
\pi^{2}f^{2}T_{\mathrm{obj}}^{2}
}{
2\lambda^{2}|\ell|!
}
|A_{0}|^{2},
\end{equation}
substitution into Eqs.~(\ref{appendix_Q1_def}) and~(\ref{appendix_Q2_def}) yields
\begin{align}
Q^{(1)}
&=
\frac{
4\pi^{2}f^{2}
}{
w_{0}^{2}\lambda^{2}
\gamma_{\ell}
}
\int_{0}^{\infty}
\rho\,d\rho
\left[
\left(
I_{0}^{(\ell)}
\right)^{2}
+
\left(
I_{2s}^{(\ell)}
\right)^{2}
\right],
\label{appendix_Q1_radial}
\\
Q^{(2)}
&=
\frac{
2s\pi^{2}f^{2}
}{
w_{0}^{2}\lambda^{2}
\gamma_{\ell}
}
\int_{0}^{\infty}
\rho\,d\rho
\left[
\left(
I_{0}^{(\ell)}
\right)^{2}
-
\left(
I_{2s}^{(\ell)}
\right)^{2}
\right],
\label{appendix_Q2_radial}
\end{align}
where, for compactness, we have introduced
\begin{equation}
\gamma_{\ell}
=
\gamma
\left(
|\ell|+1,
\frac{2f^{2}}{w_{0}^{2}}
\sin^{2}\theta_{0}
\right).
\end{equation}
To evaluate the remaining radial integrals, we define
\begin{equation}
g_{m}(\theta)
=
(\sin\theta)^{|\ell|+1}
\sqrt{\cos\theta}\,
\exp
\left[
-\frac{f^{2}\sin^{2}\theta}{w_{0}^{2}}
\right]
f_{|m|}(\theta),
\end{equation}
so that, at the focal plane $z=0$,
\begin{equation}
I_{m}^{(\ell)}(\rho,0)
=
\left(
\frac{\sqrt{2}f}{w_{0}}
\right)^{|\ell|}
\int_{0}^{\theta_{0}}
d\theta\,
g_{m}(\theta)
J_{\ell+m}
\left(
k_{0}\rho\sin\theta
\right).
\end{equation}

We now use the Bessel-function orthogonality relation
\begin{equation}
\int_{0}^{\infty}
\rho\,d\rho\,
J_{\nu}
\left(
k_{0}\rho\sin\theta
\right)
J_{\nu}
\left(
k_{0}\rho\sin\theta'
\right)
=
\frac{
\delta(\sin\theta-\sin\theta')
}{
k_{0}^{2}\sin\theta
},
\end{equation}
together with
\begin{equation}
\delta(\sin\theta-\sin\theta')
=
\frac{
\delta(\theta-\theta')
}{
\cos\theta
},
\end{equation}
which is valid over $0\leq\theta\leq\pi/2$. This gives
\begin{align}
\int_{0}^{\infty}
\rho\,d\rho\,
\left(
I_{m}^{(\ell)}
\right)^{2}
&=
\frac{1}{k_{0}^{2}}
\left(
\frac{\sqrt{2}f}{w_{0}}
\right)^{2|\ell|}
\notag\\
&\quad\times
\int_{0}^{\theta_{0}}
d\theta\,
(\sin\theta)^{2|\ell|+1}
\notag\\
&\quad\times
\exp
\left[
-\frac{2f^{2}\sin^{2}\theta}{w_{0}^{2}}
\right]
f_{|m|}^{2}(\theta).
\label{appendix_Im_radial}
\end{align}
Using $k_{0}=2\pi/\lambda$, and therefore
\begin{equation}
\frac{4\pi^{2}}{\lambda^{2}k_{0}^{2}}
=
1,
\end{equation}
Eqs.~(\ref{appendix_Q1_radial}) and~(\ref{appendix_Q2_radial}) reduce to
\begin{align}
Q^{(1)}
&=
\frac{
2^{|\ell|}
\left(
\dfrac{f^{2}}{w_{0}^{2}}
\right)^{|\ell|+1}
}{
\gamma_{\ell}
}
\notag\\
&\quad\times
\int_{0}^{\theta_{0}}
d\theta\,
W(\theta)
\left[
f_{0}^{2}(\theta)
+
f_{2}^{2}(\theta)
\right],
\label{appendix_Q1_theta}
\\[6pt]
Q^{(2)}
&=
\frac{
2^{|\ell|-1}s
\left(
\dfrac{f^{2}}{w_{0}^{2}}
\right)^{|\ell|+1}
}{
\gamma_{\ell}
}
\notag\\
&\quad\times
\int_{0}^{\theta_{0}}
d\theta\,
W(\theta)
\left[
f_{0}^{2}(\theta)
-
f_{2}^{2}(\theta)
\right].
\label{appendix_Q2_theta}
\end{align}
where
\begin{equation}
W(\theta)
=
(\sin\theta)^{2|\ell|+1}
\exp
\left[
-\frac{2f^{2}\sin^{2}\theta}{w_{0}^{2}}
\right].
\label{appendix_weight}
\end{equation}
The Richards--Wolf angular functions satisfy
\begin{equation}
f_{0}(\theta)
=
2\cos^{2}
\left(
\frac{\theta}{2}
\right)
=
1+\cos\theta,
\end{equation}
and
\begin{equation}
f_{2}(\theta)
=
2\sin^{2}
\left(
\frac{\theta}{2}
\right)
=
1-\cos\theta.
\end{equation}
Hence,
\begin{equation}
f_{0}^{2}(\theta)
+
f_{2}^{2}(\theta)
=
2
\left(
1+\cos^{2}\theta
\right),
\end{equation}
whereas
\begin{equation}
f_{0}^{2}(\theta)
-
f_{2}^{2}(\theta)
=
4\cos\theta.
\end{equation}
The two quantities therefore become
\begin{align}
Q^{(1)}
&=
\frac{
2^{|\ell|+1}
\left(
\dfrac{f^{2}}{w_{0}^{2}}
\right)^{|\ell|+1}
}{
\gamma_{\ell}
}
\notag\\
&\quad\times
\int_{0}^{\theta_{0}}
d\theta\,
W(\theta)
\left(
1+\cos^{2}\theta
\right),
\label{appendix_Q1_before}
\end{align}
and
\begin{align}
Q^{(2)}
&=
\frac{
2^{|\ell|+1}s
\left(
\dfrac{f^{2}}{w_{0}^{2}}
\right)^{|\ell|+1}
}{
\gamma_{\ell}
}
\notag\\
&\quad\times
\int_{0}^{\theta_{0}}
d\theta\,
W(\theta)
\cos\theta.
\label{appendix_Q2_before}
\end{align}
The integral appearing in $Q^{(2)}$ can be evaluated analytically by introducing
\begin{equation}
u
=
\frac{2f^{2}}{w_{0}^{2}}
\sin^{2}\theta.
\end{equation}
This gives
\begin{align}
\int_{0}^{\theta_{0}}
d\theta\,
W(\theta)\cos\theta
&=
2^{-(|\ell|+2)}
\left(
\frac{w_{0}^{2}}{f^{2}}
\right)^{|\ell|+1}
\notag\\
&\quad\times
\gamma
\left(
|\ell|+1,
\frac{2f^{2}}{w_{0}^{2}}
\sin^{2}\theta_{0}
\right).
\label{appendix_gamma_integral}
\end{align}
Substituting Eq.~(\ref{appendix_gamma_integral}) into Eq.~(\ref{appendix_Q2_before}), all dependence on $\ell$, $f/w_{0}$, and $\theta_{0}$ cancels, yielding
\begin{equation}
Q_{s}^{(2)}
=
\frac{s}{2}.
\label{appendix_Q2_final}
\end{equation}
To simplify $Q^{(1)}$, we use
\begin{equation}
1+\cos^{2}\theta
=
2\cos\theta
+
\left(
1-\cos\theta
\right)^{2}.
\end{equation}
The first term produces unity through Eq.~(\ref{appendix_gamma_integral}), so that
\begin{align}
Q_{\ell}^{(1)}
&=
1
+
\frac{
2^{|\ell|+1}
\left(
\dfrac{f^{2}}{w_{0}^{2}}
\right)^{|\ell|+1}
}{
\gamma_{\ell}
}
\notag\\
&\quad\times
\int_{0}^{\theta_{0}}
d\theta\,
W(\theta)
\left(
1-\cos\theta
\right)^{2}.
\end{align}
Finally, using
\begin{equation}
1-\cos\theta
=
2\sin^{2}
\left(
\frac{\theta}{2}
\right),
\end{equation}
we obtain
\begin{equation}
Q_{\ell}^{(1)}
=
1+
C_{\ell}
\left(
\theta_{0},
\frac{f}{w_{0}}
\right),
\label{appendix_Q1_final}
\end{equation}
where

\begin{equation}
\begin{aligned}
C_{\ell}
\left(
\theta_{0},
\frac{f}{w_{0}}
\right)
&=
\\
=\frac{
2
\displaystyle
\int_{0}^{\theta_{0}}
d\theta\,
(\sin\theta)^{2|\ell|+1}
\exp\left[
-\frac{2f^{2}\sin^{2}\theta}{w_{0}^{2}}
\right]
\sin^{4}\left(\frac{\theta}{2}\right)
}
{
2^{-(|\ell|+2)}
\left(
\frac{w_{0}^{2}}{f^{2}}
\right)^{|\ell|+1}
\gamma\left(
|\ell|+1,
\frac{2f^{2}}{w_{0}^{2}}
\sin^{2}\theta_{0}
\right)
}.
\end{aligned}
\label{appendix_C_final}
\end{equation}
Thus, the final expressions are
\begin{equation}
Q_{\ell}^{(1)}
=
1+
C_{\ell}
\left(
\theta_{0},
\frac{f}{w_{0}}
\right),
\qquad
Q_{s}^{(2)}
=
\frac{s}{2}.
\end{equation}

\end{document}